\documentclass{JFM-FLM_Au}
\usepackage{subcaption}
\usepackage{amsmath}    
\usepackage{amssymb}    
\usepackage[markup=underlined,authormarkup=superscript]{changes}

\usepackage{cancel}

\newcommand{\eps}{\varepsilon}

\usepackage{xcolor}

\makeatletter
\newcommand{\sublabel}[2]{{\protected@edef\@currentlabel{\theequation\textit{#1}}\label{#2}}}
\makeatother

\lefttitle{L. Guanhan \& R. R. Kerswell}
\righttitle{Journal of Fluid Mechanics}

\title{Asymptotics of the Tollmien--Schlichting instability in viscoelastic channel flow}

\author{Li Guanhan \aff{1}, Rich R. Kerswell\aff{1}}

\affiliation{\aff{1}Department of Applied Mathematics and Theoretical Physics, University of Cambridge, Wilberforce Road, Cambridge CB3 0WA, UK}

\corresau{Li Guanhan, \email{gl523@cam.ac.uk}}

\begin{document}
\maketitle

\begin{abstract}

Motivated by its likely role in elasto-inertial turbulence, we consider the large-Weissenberg-number ($W$) asymptotics of the Tollmien--Schlichting (TS) instability in channel flow for  an Oldroyd-B fluid.
The neutral curve is well known to dip slightly from the classical Newtonian threshold Reynolds number of $Re_c=5772.22$ before increasing above that when $W\lesssim 10$. Here we show that the threshold $Re_c(W;\beta)$ continues to increase such that $Re_c\sim 292.44(1-\beta)W$ with the neutral eigenfunction having phase speed $c \rightarrow 0.1654\, U_\mathrm{max}$ and streamwise wavenumber $k \sim 2.3451/\big(h\sqrt{\log W}\big)$ as $W \rightarrow \infty$ with the solvent-to-total-viscosity ratio, $\beta$, held fixed, $h$ being the channel half-height and $U_\mathrm{max}$ the centreline (maximum) laminar speed. The unexpectedly delicate wavenumber scaling can only be convincingly identified by pushing numerical calculations up to $W=O(10^{45})$ before attempting the matched asymptotic expansions required.
Interestingly, the classical critical layer at $U=c$ that organises the TS eigenfunction for $W=0$ first coexists with, but then is replaced by, a pair of elasto-inertial critical layers (EICLs) arranged either side of the classical critical layer as $W$ increases. These EICLs are where the disturbance travels with elastic waves along the base streamlines tensioned by the polymer stress. At leading order and  away from critical layers, inertia balances the polymer stress in the TS instability, whereas in the centre mode instability solvent viscosity also enters this balance.

\end{abstract}


\newpage
\section{Introduction}
\label{sec:intro}

Small amounts of long-chain polymer can profoundly change the dynamics of wall-bounded shear flows. Besides the well-known turbulent drag reduction \citep{virk_drag_1975,white_mechanics_2008}, polymers also open new routes to disorder. In particular, elasto-inertial turbulence (EIT) is a chaotic state sustained jointly by inertia and elasticity at Reynolds numbers where the Newtonian flow would remain laminar \citep{samanta_elasto-inertial_2013,dubief2023elasto}, while elastic turbulence persists even without inertia \citep{groisman_elastic_2000,steinberg2021elastic,datta_perspectives_2022}. How EIT is generated and maintained remains an outstanding question \citep{dubief2023elasto}.

In plane Poiseuille flow, three linear instabilities are candidates for generating EIT.
The first is the centre mode instability, an elastic instability concentrated near the centreline and travelling close to the centreline velocity, discovered in pipe flow \citep{garg_viscoelastic_2018,chaudhary_linear_2021} and in channel flow \citep{khalid_centre-mode_2021}. While initially identified at finite Reynolds number, $Re$, the instability extends down to $Re=0$ \citep{khalid_continuous_2021} and its nonlinear saturation produces `arrowhead' travelling waves \citep{page_exact_2020,buza_finite-amplitude_2022}, which are also seen in two-dimensional EIT \citep{dubief_first_2022} and in purely elastic flow \citep{buza_finite-amplitude_2022,morozov_coherent_2022,lellep_purely_2024}.

The second is the polymer diffusive instability (PDI) \citep{Beneitez23, Couchman24, LewyK24, Beneitez25} which requires polymer diffusion to exist and operates at small scales near the wall. The saturated instability can suffer secondary instabilities which appear to lead to EIT at least theoretically \citep{Beneitez24} but experimental evidence of its existence is still lacking.

The third is the Tollmien--Schlichting (TS) instability modified by elasticity which is a wall mode \citep{Tollmien29, Schlichting33, drazin_hydrodynamic_2004}.
Direct simulations show that polymers strongly modify natural transition from TS waves \citep{lee_simulations_2017} and  critical-layer structures resembling those of the TS instability have been identified within EIT \citep{shekar_critical-layer_2019}. Nonlinear elasto-inertial TS attractors were then computed \citep{shekar_self-sustained_2020}, which appear to smoothly evolve into EIT as the Weissenberg number, $W$, increases at high enough $Re$ \citep{shekar_tollmien-schlichting_2021}. Although the TS linear instability is missing in pipe flow, experiments there indicate that centre-mode structures dominate near onset, but they are replaced by a wall mode as $Re$ increases far above onset which is instrumental in the EIT transition \citep{choueiri_experimental_2021,kamil_low_2026}. This has refocussed interest on the viscoelastic TS waves and the TS instability itself.

The large-$W$ behaviour of the centre mode~\citep{dong_asymptotic_2022, kerswell_asymptotics_2024} is now well understood but has still to be fleshed out for the TS or PDI instabilities. The purpose of this paper is to do this  for the TS instability which is the more glaring gap in the literature given how classical the  instability is \citep{Tollmien29, Schlichting33}. Work so far has considered the TS instability with only moderate $W \lesssim O(10)$ but even that has uncovered an interesting feature: the initial effect of adding  elasticity is to lower the critical Reynolds number \citep{chan_man_fong_stability_1968,porteous_linear_1972}, before it increases beyond the Newtonian value \citep{sureshkumar_linear_1995,zhang_linear_2013}. Since elasticity is generally stabilising, key questions are: a) whether the TS instability survives in the limit $W \rightarrow \infty$ and, if so,  b) how  the TS neutral curve scales relative to the centre mode neutral curve which has $Re \sim W^3$ on its upper branch and $Re \sim W$ on its lower branch \citep{kerswell_asymptotics_2024}.

In this paper we address these questions for an Oldroyd-B fluid in a plane channel. We follow the neutral curve of the TS wave numerically to large $W$ --- in fact up to $10^{45}$ proves necessary to discern the scaling of the wavenumber! --- and develop a matched asymptotic theory of the neutral curve in this limit. The paper is organised as follows. After formulating the problem in \S\ref{sec:formulation}, we present the numerical results in \S\ref{sec:numerics}, from which the large-$W$ scalings are extracted. The asymptotic analysis is then developed in \S\ref{sec:asymptotics}, and \S\ref{sec:physics} contrasts the TS and centre mode instabilities. Finally, the results are discussed in \S\ref{sec:conclusions}.

\section{Problem formulation}
\label{sec:formulation}

We consider pressure-driven incompressible flow of an Oldroyd-B fluid through a plane channel. The non-dimensionalised equations are:

\begin{equation}
Re\left( {\frac{{\partial \boldsymbol{u}}}{{\partial t}} + \boldsymbol{u} \cdot \nabla \boldsymbol{u}} \right) =  - \nabla \mathcal{P} + \beta {\nabla ^2}\boldsymbol{u} + \left( {1 - \beta } \right)\nabla  \cdot \boldsymbol{\mathcal{T}} + 2\boldsymbol{\hat x},
\label{eq:vec_momentum}
\end{equation}
\begin{equation}
\frac{{\partial {\boldsymbol{\mathcal{T} }}}}{{\partial t}} + {\boldsymbol{u}} \cdot \nabla {\boldsymbol{\mathcal{T} }} - {(\nabla {\boldsymbol{u}})^\mathrm{T}} \cdot {\boldsymbol{\mathcal{T} }} - {\boldsymbol{\mathcal{T} }} \cdot \nabla {\boldsymbol{u}} + \frac{1}{{{W}{\mkern 1mu} }}{\boldsymbol{\mathcal{T} }} = \frac{1}{{{W}{\mkern 1mu} }}\left[ {\nabla {\boldsymbol{u}} + {{(\nabla {\boldsymbol{u}})}^\mathrm{T}}} \right],
\label{eq:vec_oldroyd}
\end{equation}
\begin{equation}
\nabla\cdot\boldsymbol{u} = 0,
\label{eq:vec_continuity}
\end{equation}
where the equations have been non-dimensionalised by the centreline speed of the base flow $U_\mathrm{max}$ and the channel half-height $h$ (so that the flow occupies $y \in \left[ { - 1,1} \right]$). No polymer diffusion is included here to eliminate the PDI, and $Re$ is the Reynolds number, $W$ the Weissenberg number and $\beta$ the solvent-to-total viscosity ratio,
\begin{equation}
Re := \frac{U_\mathrm{max}h}{\nu}, \qquad
W := \frac{U_\mathrm{max}\lambda_p}{h}
\qquad\text{and}\qquad
\beta := \frac{\nu_s}{\nu},
\tag{\thesection.\arabic{equation}\textit{a}--\textit{c}}
\refstepcounter{equation}
\label{eq:parameters}
\end{equation}
in which $\lambda_p$ is the relaxation time and $\nu = {\nu_s} + {\nu_p}$ is the total kinematic viscosity, ${\nu_s}$ and ${\nu_p}$ being the solvent and polymer kinematic viscosities respectively.
By Squire's theorem for Oldroyd-B fluids \citep{bistagnino_nonlinear_2007}, we need only to consider two-dimensional disturbances. The base state of this plane Poiseuille flow is
\begin{subequations}
\label{eq:basestate}
\begin{equation}
\boldsymbol{U}\left( y \right) = \begin{bmatrix} U \\ 0 \end{bmatrix} = \begin{bmatrix} 1 - y^2 \\ 0 \end{bmatrix},
\label{eq:basestate:a}
\end{equation}
\begin{equation}
\boldsymbol{T}\left( y \right) = \left[ {\begin{array}{*{20}{c}}
  {{T_{xx}}}&{{T_{xy}}} \\ 
  {{T_{xy}}}&{{T_{yy}}} 
\end{array}} \right] = \left[ {\begin{array}{*{20}{c}}
  {2W{(DU)^2}}&{DU} \\ 
  {DU}&0 
\end{array}} \right],
\label{eq:basestate:b}
\end{equation}
\end{subequations}
where $D:=d/dy$. To perform a linear stability analysis of~\eqref{eq:vec_momentum}--\eqref{eq:vec_continuity}, we decompose each field into the sum of its base-state value and a perturbation proportional to $e^{ik(x-ct)}$,
\begin{equation}
\left( \boldsymbol{u},\,\mathcal{P},\,\boldsymbol{\mathcal{T}} \right)
=
\left( \boldsymbol{U},\,P,\,\boldsymbol{T} \right)\left( y \right)
+
\left(
\begin{bmatrix} u \\ v \end{bmatrix},
\;
p,
\;
\begin{bmatrix}
\tau_{xx} & \tau_{xy}\\
\tau_{xy} & \tau_{yy}
\end{bmatrix}
\right)\left( y \right)\,
e^{ik\left( {x - ct} \right)},
\label{eq:normal_mode}
\end{equation}
so that the stability of the base state is determined by the complex eigenvalue $c = c_r + ic_i\in\mathbb{C}$ as a function of the real wavenumber $k \in \mathbb{R}$, whose real part $c_r$ is the phase speed and whose imaginary part $c_i$ indicates instability when positive. This decomposition leads to the generalised eigenvalue problem
\begin{equation}
ikc \left[ \begin{array}{c}
Re \, u \\
\\[7pt]
Re \, v \\
\\[9pt]
W \, \tau_{xx}\\
\\[12pt]
W \, \tau_{xy}\\
\\[12pt]
W \, \tau_{yy}\\
\\[15pt]
0
\end{array}
\right]
=
\left[ \begin{array}{l}
\left( Re\,ikU + \beta k^{2} - \beta D^{2} \right) u
+ \left( Re\,DU \right) v
+ ik\,p\\
+\left[ -(1-\beta)ik \right] \tau_{xx}
+\left[ -(1-\beta)D \right] \tau_{xy}\\[9pt]
\left( Re\,ikU - \beta D^{2} + \beta k^{2} \right) v
+ Dp
+\left[ -(1-\beta)ik \right] \tau_{xy}\\
+\left[ -(1-\beta)D \right] \tau_{yy}\\[9pt]
\bigl(-2Wik\,T_{xx} - 2WT_{xy}D - 2ik\bigr) u
+ WD T_{xx}\, v\\
+\Bigl(1+iWkU\Bigr) \tau_{xx}
-2WD\,U\, \tau_{xy}\\[7pt]
-D\, u
+\bigl(WD T_{xy} - iWkT_{xx} - ik\bigr) v\\
+\Bigl(1+iWkU\Bigr) \tau_{xy}
-WD\,U\, \tau_{yy}\\[7pt]
\bigl(WD T_{yy} - 2iWkT_{xy} - 2D\bigr) v\\
+\Bigl(1+iWkU\Bigr) \tau_{yy}\\[7pt]
\\
ik\, u + D\, v
\end{array}
\right].
\label{eq:combined_lsa}
\end{equation}

Eliminating all variables in favour of the wall-normal velocity $v$ reduces the system to a single Orr--Sommerfeld-type equation,
\begin{equation}
\left[ {{\mathcal{X}_4}{D^4} + {\mathcal{X}_3}{D^3} + {\mathcal{X}_2}{D^2} + {\mathcal{X}_1}D + {\mathcal{X}_0}} \right]v = 0,
\label{eq:OSform}
\end{equation}
where the scalings of the  various operator coefficients $\mathcal{X}_0$--$\mathcal{X}_4$ are given in equations \eqref{eq:x4}--\eqref{eq:x0} below. The key observation is that 
$\mathcal{X}_0$, $\mathcal{X}_1$ and $\mathcal{X}_2$ are all $O(W)$ whereas $\mathcal{X}_3$ and $\mathcal{X}_4$ are only $O(\sqrt{\log W})$. Hence the `outer' problem away from any critical layer is just 
the 2nd order elastic Rayleigh equation: $\left[ {\mathcal{X}_2}{D^2} + {\mathcal{X}_1}D + {\mathcal{X}_0}\right]v = 0$ \citep{azaiez_linear_1994, rallison_instability_1995} whereas in the critical layers, the derivative $D$ needs to be rescaled to add the highest derivative term $\mathcal{X}_4$ into the leading balance. The challenge taken up below is linking the outer solutions across the critical layers to satisfy all the relevant boundary conditions. We start this process by exploring the linear stability problem \eqref{eq:OSform} numerically.

\section{Numerical results}
\label{sec:numerics}

\begin{figure}
\centerline{\includegraphics[width=\linewidth]{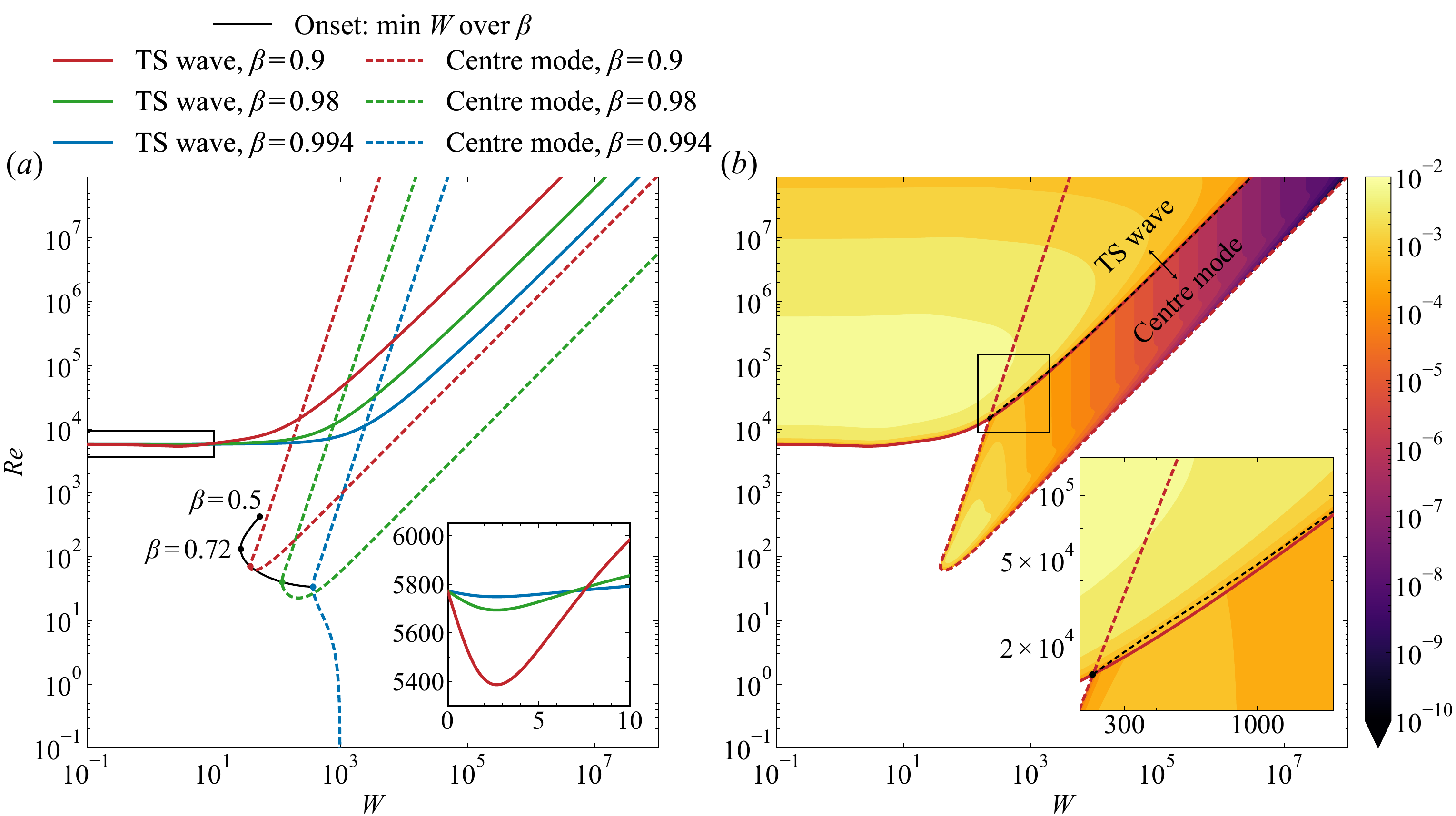}}
\caption{
(a) Neutral curves of the Tollmien--Schlichting (TS) wave (solid lines) and of the centre mode (dashed lines) for $\beta=0.9$, $0.98$ and $0.994$. The black line traces the onset of the centre mode, i.e.\ the point of minimum $W$ on its neutral curve, as $\beta$ varies from $0.5$ to $0.994$; this onset $W$ is lowest, $(W, Re) = ( 26.41, 131.23 )$, at $\beta=0.72$. The inset enlarges the boxed region, the small-$W$ regime $0\leq W\leq 10$, and shows that, along the TS-wave neutral curve, $Re$ initially decreases as $W$ increases, reaches a minimum, and then increases monotonically, consistent with the behaviour reported in Figure~5 of \citet{zhang_linear_2013}.
(b) Growth rate of the most unstable mode at $\beta=0.9$; white regions are linearly stable. Red lines are the neutral curves from (a) at $\beta=0.9$, on which the onset of the centre mode, at minimum $W$, is $(W, Re) = ( 37.50, 70.19 )$; the black dashed line marks the transition boundary where the dominant mode switches. The inset enlarges the boxed region around the crossing of the two neutral curves, where $(W,Re)=(225.04,\,1.48\times10^{4})$, marked by the black dot. The main plot (b) highlights the fact that TS instability is stronger than the centre mode instability and quickly dominates it when both co-exist (the black dashed line is very close to the red solid line).}
  \label{fig:neutral_curves}
\end{figure}

\begin{figure}
  \centering
  \begin{minipage}[t]{0.33\linewidth}
    (\textit{a})\par\vspace{-0.3ex}
    \includegraphics[width=\linewidth]{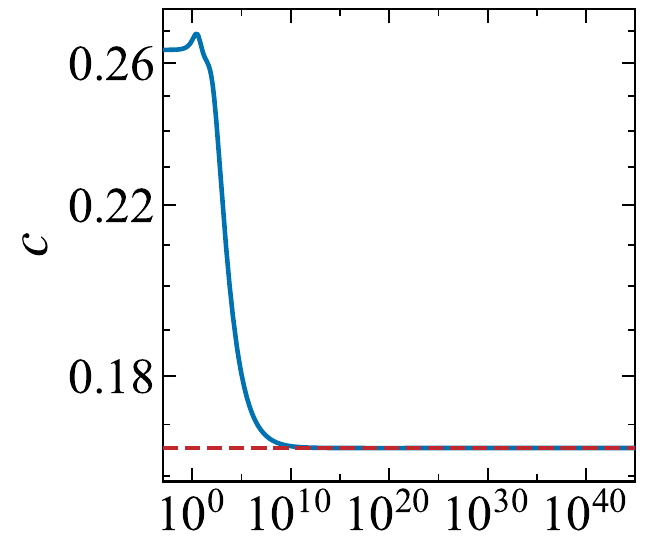}\par\vspace{1.2ex}
    (\textit{b})\par\vspace{-2.6ex}
    \includegraphics[width=\linewidth]{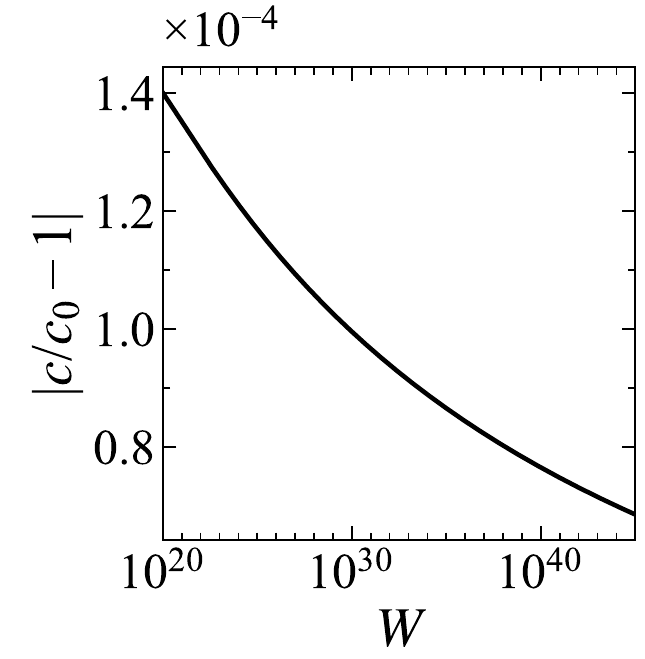}
  \end{minipage}\hfill
  \begin{minipage}[t]{0.33\linewidth}
    (\textit{c})\par\vspace{-0.3ex}
    \includegraphics[width=\linewidth]{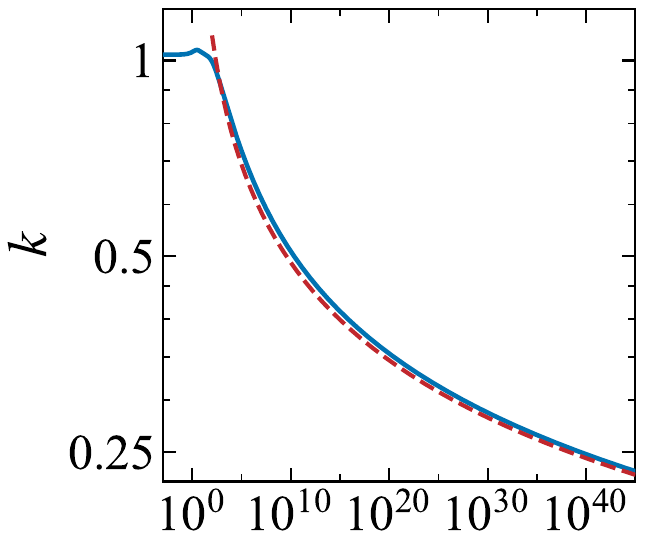}\par\vspace{1.2ex}
    (\textit{d})\par\vspace{-2.6ex}
    \includegraphics[width=\linewidth]{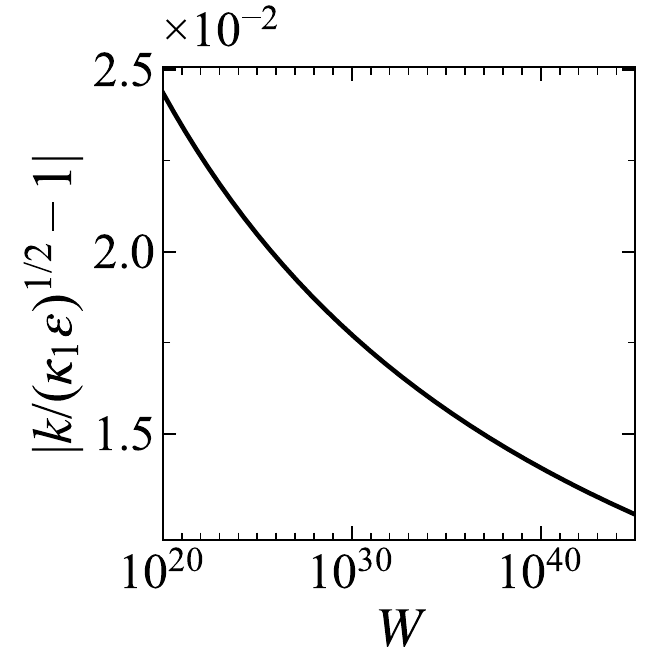}
  \end{minipage}\hfill
  \begin{minipage}[t]{0.33\linewidth}
    (\textit{e})\par\vspace{-0.3ex}
    \includegraphics[width=\linewidth]{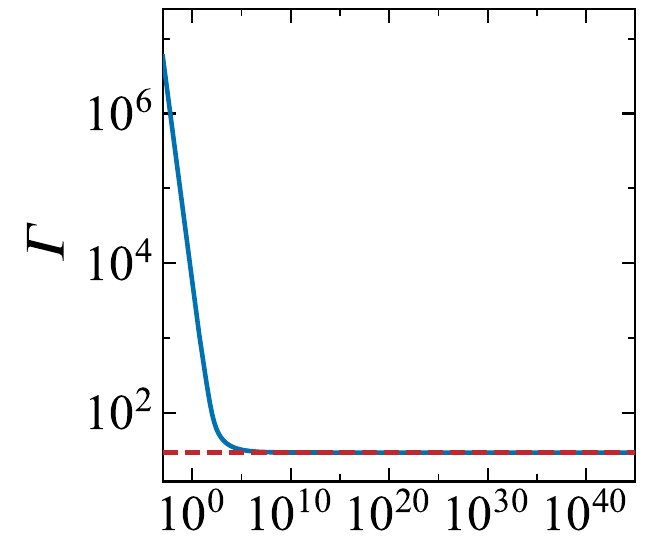}\par\vspace{1.2ex}
    (\textit{f})\par\vspace{-2.6ex}
    \includegraphics[width=\linewidth]{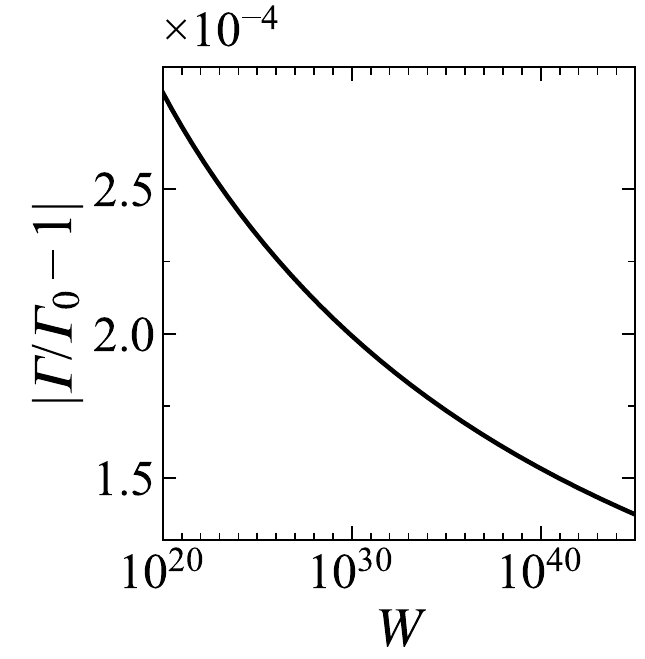}
  \end{minipage}
  \caption{Neutral curve at $\beta=0.9$ compared with leading-order asymptotics:
  (a, b) phase speed $c$; (c, d) wavenumber $k$; (e, f) $\Gamma = Re/W$.
  (a, c, e) Numerical solutions (solid) for $10^{-3}\le W\le 10^{45}$ and the
  leading-order predictions (dashed) $c_0$, $(\kappa_1\varepsilon)^{1/2}$ and
  $\Gamma_0$ derived in \S\ref{sec:solved}, with $\varepsilon=1/\log W$. (b, d, f) Relative departure from leading order,
  $|c/c_0-1|$, $|k/(\kappa_1\varepsilon)^{1/2}-1|$ and $|\Gamma/\Gamma_0-1|$,
  for $10^{20}\le W\le 10^{45}$, showing that the numerical neutral curve converges to the leading-order asymptotic predictions.}
  \label{fig:compare_num_asy}
\end{figure}

\begin{figure}
  \centerline{\includegraphics[width=0.96\linewidth]{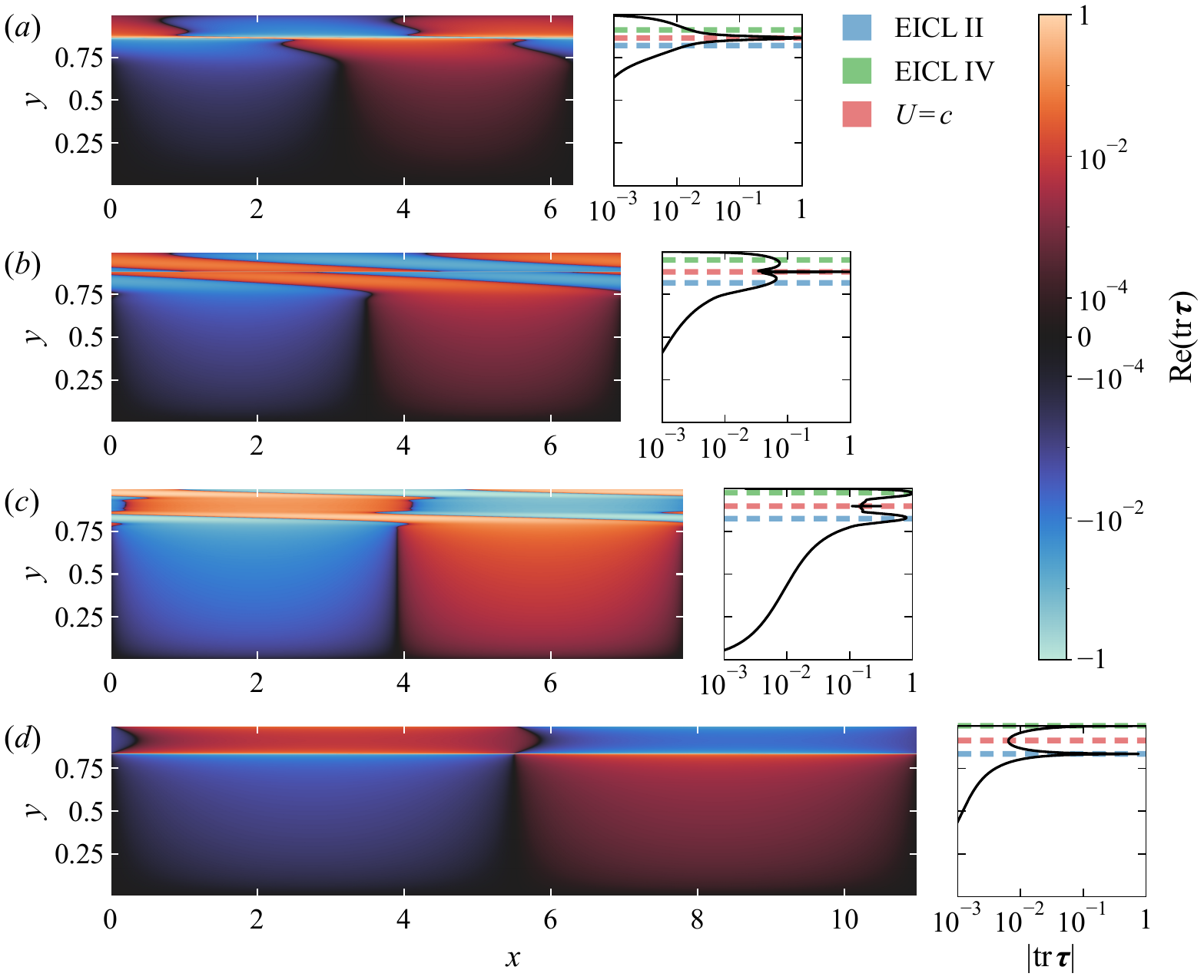}}
\caption{Trace of the perturbation polymer stress $\mathrm{tr}\,\boldsymbol{\tau}$ of the neutral TS eigenmode at $\beta=0.9$ and (a) $W=10^2$, (b) $W=10^3$, (c) $W=10^4$, (d) $W=10^8$, normalised in each row by its maximum modulus. In each panel, the left plot shows the real part $\mathrm{Re}\left(\mathrm{tr}\,\boldsymbol{\tau}\right)$ over one wavelength $0\leqslant x\leqslant2\pi/k$ in the half-channel $0\leqslant y\leqslant1$, which lengthens from (a) to (d) as $k$ decreases with $W$, and the right plot shows the amplitude $\left|\mathrm{tr}\,\boldsymbol{\tau}\right|$ against $y$. The dashed lines mark the classical critical layer $U=c$ (red) and the two elasto-inertial critical layers, EICL~II (blue) and EICL~IV (green), located by \eqref{eq:EICLcondition} with the numerical results. The panels show the transition from the classical critical layer to the EICLs as $W$ increases.}
  \label{fig:trace_eigen}
\end{figure}

\begin{figure}
\centerline{\includegraphics[width=0.7\linewidth]{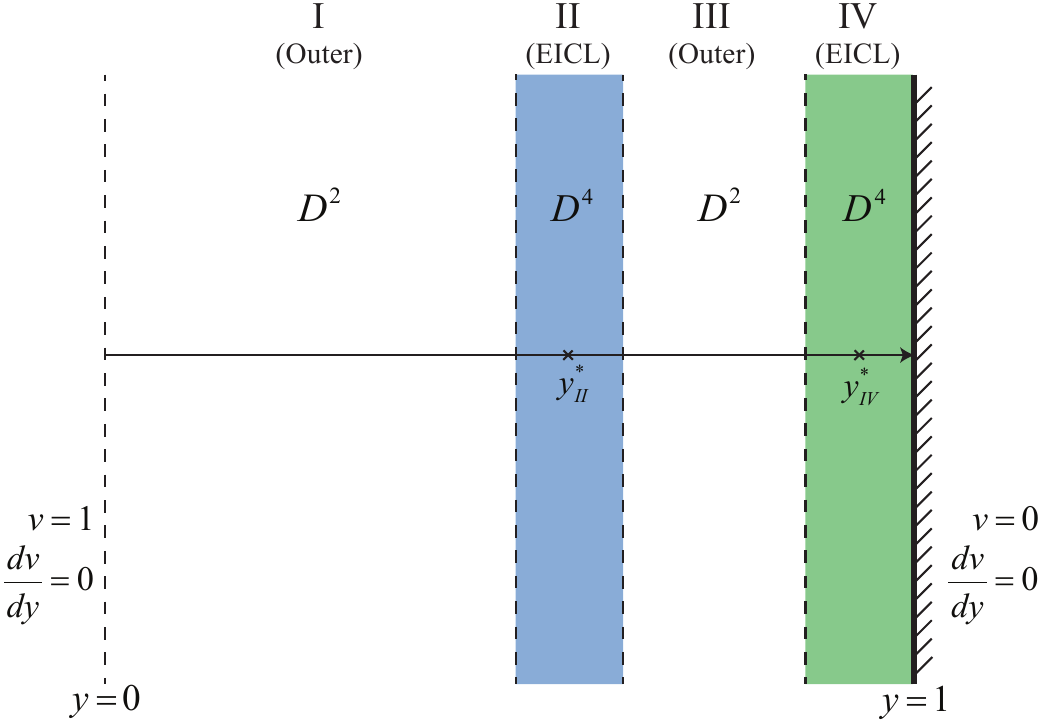}}
\caption{Schematic of the four-region structure of the neutral TS eigenfunction at large $W$ in the half-channel $0\leqslant y\leqslant1$. Regions~I and~III are outer regions, in which the highest derivative retained is $D^2$. Regions~II and~IV are elasto-inertial critical layers (EICLs), located where $Re\left(U-c\right)^2=\left(1-\beta\right)T_{xx}$, in which the fourth-order viscous term $D^4$ is restored over the thickness of $O\!\left(W^{-1/3}\left(\log W\right)^{1/6}\right)$. EICL~II lies in the interior and connects the two outer regions; EICL~IV is attached to the wall and therefore connects outer region~III to the wall. The normalisation $v=1$ and the symmetry condition $dv/dy=0$ are imposed at the centreline $y=0$, and the no-slip conditions $v=dv/dy=0$ at the wall $y=1$.}
  \label{fig:wall_attached_eigen}
\end{figure}


We solve \eqref{eq:combined_lsa} along the neutral curves of the Tollmien--Schlichting (TS) and centre mode instabilities, and for the most unstable mode in the $(W,Re)$ plane, with a Chebyshev--Galerkin method that computes each mode in its own symmetry class. The TS wave obeys
\refstepcounter{equation}\label{eq:symmetry}\sublabel{a}{eq:symmetry:a}\sublabel{b}{eq:symmetry:b}%
\begin{equation}
\left(u,v,p,\tau_{xx},\tau_{xy},\tau_{yy}\right)(-y)=\left(-u,v,-p,-\tau_{xx},\tau_{xy},-\tau_{yy}\right)(y),
\tag{\theequation\textit{a}}
\end{equation}
whereas the centre mode has the opposite symmetry \citep{kerswell_asymptotics_2024},
\begin{equation}
\left(u,v,p,\tau_{xx},\tau_{xy},\tau_{yy}\right)(-y)=\left(u,-v,p,\tau_{xx},-\tau_{xy},\tau_{yy}\right)(y).
\tag{\theequation\textit{b}}
\end{equation}

The TS instability is computed on $y\in[-1,1]$ with symmetry-selected Chebyshev modes, and a coordinate mapping refines the grid where its critical layers produce sharp gradients. The centre mode is computed on the half domain $y\in[0,1]$, which halves the problem size and clusters Chebyshev points at the centreline, where the mode is concentrated.

Three further measures allow the computation for the TS wave to reach extreme values of $W$ (e.g.\ $W=10^{45}$). First, using quadruple-precision arithmetic to assemble the `viscoelastic' Orr--Sommerfeld equation \eqref{eq:OSform} helps to retain the accuracy of $\mathcal{X}_2$ in \eqref{eq:x2} across the critical layers, where $\mathcal{X}_2$ is a small difference of two $O(Re)$ terms at large $W$. Second, the choice of $\log q$ and $c$ instead of $Re$ and $c$ as the unknowns of the Newton iteration for the neutral point helps to keep its Jacobian nonsingular, with
\begin{equation}
q:=\frac{Re}{W}c^2-8(1-\beta),
\label{eq:qdef}
\end{equation}
which measures the distance from the wall of the nearest critical layer (this is $(1-\beta)c$ times $M_2$ in \eqref{eq:x2} at the wall and does not assume the asymptotic result \eqref{eq:gamma_relation}). Beyond $W\approx10^{10}$ this distance becomes very small, and since $Re$ and $c$ both control it through $(Re/W)c^2$, the Jacobian in $(Re,c)$ becomes nearly singular. Third, updating the grid refinement at every Newton iterate helps to resolve the critical layers.

Figure~\ref{fig:neutral_curves}(a) shows both sets of neutral curves for $\beta=0.9$, $0.98$ and $0.994$, the same values as in Figure~1(d) of~\citet{kerswell_asymptotics_2024}, but continued further here to $W=10^{8}$. Over this extended range the centre-mode branches settle onto the power laws predicted by \citet{kerswell_asymptotics_2024}, $Re\propto W$ on the lower branch and $Re\propto W^{3}$ on the upper branch. The curved black line shows that the onset $W$ of the centre mode is lowest at $\beta=0.72$, where $W=26.41$. The centre mode therefore requires $W\geqslant26.41$, whereas the TS wave has a neutral curve at every $W$. Following the TS branch to the same large values of $W$, and further to $W=10^{45}$ (necessary to discern the delicate scaling of $k$) for $\beta=0.9$ in Figure~\ref{fig:compare_num_asy}(a), (c) and (e), reveals the $\beta$-independent scalings 
\refstepcounter{equation}\label{eq:balance}\sublabel{a}{eq:balance:a}\sublabel{b}{eq:balance:b}\sublabel{c}{eq:balance:c}%
\begin{equation}
Re = O(W),
\qquad
c = O(1)
\qquad\text{and}\qquad
k = O\!\left(\frac{1}{\sqrt{\log W}}\right).
\tag{\theequation\textit{a}--\textit{c}}
\end{equation}

With $v$ normalised to be $O(1)$, substituting \eqref{eq:balance} into \eqref{eq:combined_lsa} gives the sizes of the disturbance fields away from the critical layers,
\refstepcounter{equation}\label{eq:fieldscaling}\sublabel{a}{eq:fieldscaling:a}\sublabel{b}{eq:fieldscaling:b}\sublabel{c}{eq:fieldscaling:c}\sublabel{d}{eq:fieldscaling:d}\sublabel{e}{eq:fieldscaling:e}\sublabel{f}{eq:fieldscaling:f}%
\begin{equation}
u=O\!\left(\sqrt{\log W}\right),
\qquad
v=O(1),
\qquad
p=O\!\left(\frac{W}{\sqrt{\log W}}\right),
\tag{\theequation\textit{a}--\textit{c}}
\end{equation}
\begin{equation}
\tau_{xx}=O\!\left(W\sqrt{\log W}\right),
\qquad
\tau_{xy}=O(W),
\qquad
\tau_{yy}=O(1).
\tag{\theequation\textit{d}--\textit{f}}
\end{equation}

It is worth highlighting that the TS instability and the lower branch of the centre mode share the same $Re\propto W$ scaling, so that the two neutral curves become parallel as $W \rightarrow \infty$ (see Figure~\ref{fig:neutral_curves}(a)).
Since the scalings \eqref{eq:balance} do not depend on $\beta$, we take $\beta=0.9$ as a representative example from here on. 
Figure~\ref{fig:neutral_curves}(b) shows the growth rate of the most unstable mode over the same plane at $\beta=0.9$, together with the line along which the dominant mode switches between the two modes. Beyond the onset of the centre mode at $W = 37.50$, the centre mode becomes unstable first. Up to the crossing of the two neutral curves at $W = 225.04$ it restabilises before the TS wave sets in, whereas after the crossing it remains unstable, but the switching line lies very close to the TS-wave neutral curve indicating that the TS instability has a much larger growth rate. At every $W$, the TS wave eventually becomes the most unstable mode as $Re$ increases.

Figure~\ref{fig:compare_num_asy} follows the three neutral-curve quantities of the TS wave for $\beta=0.9$ over $10^{-3}\leqslant W\leqslant10^{45}$ and shows each element of \eqref{eq:balance} directly.
The phase speed (panel a) falls from $c\approx0.26$ at small $W$ and settles onto a constant, $c\approx0.165$, by $W\approx10^{10}$. The inverse elasticity number $\Gamma=Re/W$ (panel e) drops by several orders of magnitude and settles onto a constant, $\Gamma\approx29.2$, already by $W\approx10^{5}$, which is the scaling $Re\propto W$. The wavenumber (panel c) continues to decrease over the entire range, from $k\approx 1$ at small $W$ to $k\approx0.23$ at $W=10^{45}$, consistent with the slow decay $k\sim1/\sqrt{\log W}$.
In panels (b), (d) and (f), the relative departures between the leading-order predictions of \S\ref{sec:solved} (red dashed lines) and the numerical values decrease monotonically with $W$ over $10^{20}\leqslant W\leqslant10^{45}$, and fall below $1\times10^{-4}$ for $c$, $1.5\times10^{-4}$ for $\Gamma$ and $1.5\times10^{-2}$ for $k$ at $W=10^{45}$.

With the asymptotic scaling of the TS neutral curve \eqref{eq:balance} in hand the size of every operator coefficient in \eqref{eq:OSform} can be estimated:
\refstepcounter{equation}\label{eq:x4}\sublabel{a}{eq:x4:a}\sublabel{b}{eq:x4:b}%
\begin{equation}
\mathcal{X}_4
= \sqrt{\log W} M_4 + O(1),
\qquad
M_4 := {\frac{-i\beta}{\sqrt{\kappa}\left(1-\beta\right)}},
\tag{\theequation\textit{a}--\textit{b}}
\end{equation}
\refstepcounter{equation}\label{eq:x3}\sublabel{a}{eq:x3:a}\sublabel{b}{eq:x3:b}%
\begin{equation}
\mathcal{X}_3
= \sqrt{\log W}M_3 + O(1),
\qquad
M_3 := {-\frac{2iDU}{\sqrt{\kappa}(U-c)}},
\tag{\theequation\textit{a}--\textit{b}}
\end{equation}
\refstepcounter{equation}\label{eq:x2}\sublabel{a}{eq:x2:a}\sublabel{b}{eq:x2:b}%
\begin{equation}
\mathcal{X}_2
= W M_2 + O\!\left(\sqrt{\log W}\right),
\qquad
M_2 :=
-\frac{\Gamma(U-c)}{1-\beta}
+\frac{{2\left(DU\right)^2}}{U-c},
\tag{\theequation\textit{a}--\textit{b}}
\end{equation}
\refstepcounter{equation}\label{eq:x1}\sublabel{a}{eq:x1:a}\sublabel{b}{eq:x1:b}%
\begin{equation}
\mathcal{X}_1
= W M_1 + O\!\left(\sqrt{\log W}\right),
\qquad
M_1 :=
\frac{{4\,DU\,D^2U}}{U-c}
-\frac{{4\left(DU\right)^3}}{(U-c)^2},
\tag{\theequation\textit{a}--\textit{b}}
\end{equation}
\refstepcounter{equation}\label{eq:x0}\sublabel{a}{eq:x0:a}\sublabel{b}{eq:x0:b}%
\begin{equation}
\mathcal{X}_0
= W\left[
M_0
- \frac{\kappa}{\log W} M_2
\right] + {O\!\left(\sqrt{\log W}\right)},
\qquad
M_0 := \frac{\Gamma D^2U}{1-\beta}
-D\left[
\frac{{2\left(DU\right)^3}}{(U-c)^2}
\right], 
\tag{\theequation\textit{a}--\textit{b}}
\end{equation}
where $\kappa:=k^2\log W=O(1)$ by \eqref{eq:balance:c}, so that $M_0$--$M_4$ are all $O(1)$. The higher-order term $-\kappa M_2$ which is only $1/\log W$ smaller than $M_0$ is retained as it helps determine $\kappa$ later (see \S \ref{sec:expansion}): all the other higher order terms are $O(\sqrt{\log W}/W)$ smaller than their leading order terms and are not needed in what follows.

To identify the critical layers that organise the neutral TS wave, we follow its eigenfunction along the neutral curve from small to large $W$. 
Figure~\ref{fig:trace_eigen} shows the trace of the perturbation polymer stress rather than $v$, since the stress depends on derivatives of $v$ up to $D^2v$ by \eqref{eq:combined_lsa}, and so is strongly amplified in each critical layer.
Two kinds of critical point are marked in each panel. The first is the classical critical layer of the Newtonian TS wave, where $U=c$. The second is the pair of zeros of $M_2$ in \eqref{eq:x2} within each half of the channel, an interior one at $y_{\mathrm{II}}^*$ and one nearer the wall at $y_{\mathrm{IV}}^*$ (see Figure~\ref{fig:wall_attached_eigen}),
\refstepcounter{equation}\label{eq:EICLcondition}\sublabel{a}{eq:EICLcondition:a}\sublabel{b}{eq:EICLcondition:b}%
\begin{equation}
{\left.M_2\right|_{y=y_{\mathrm{II}}^*}}
={\left.M_2\right|_{y=y_{\mathrm{IV}}^*}}=0,
\qquad
Re(U-c)^2=(1-\beta)T_{xx},
\tag{\theequation\textit{a}--\textit{b}}
\end{equation}
where \eqref{eq:EICLcondition:b} is \eqref{eq:EICLcondition:a} written out. It is a balance between inertia and the base polymer stress, the two sides of which are comparable only because $Re\sim O(W)$, and the same singular points arise in the inviscid elastic Rayleigh equation \citep{azaiez_linear_1994,rallison_instability_1995}, as discussed in \S\ref{sec:physics}. \citet{page_vorticity_2022} referred to the points where the base flow speed equals the speed of elastic waves on the tensioned streamlines as \emph{elasto-inertial critical layers}, in flow over a stationary wavy wall, since these waves require both inertia and the base polymer stress. As \eqref{eq:EICLcondition:b} is the same condition for a disturbance travelling at speed $c$, we use the same name for the layers at $y_{\mathrm{II}}^*$ and $y_{\mathrm{IV}}^*$, denoted EICL~II and EICL~IV respectively.

Figure~\ref{fig:trace_eigen} shows how the layer structure of the neutral TS mode changes with $W$. At $W=10^2$ in panel~(a), the polymer stress is concentrated in a single thin layer at $U=c$, so the wave is organised by the classical critical layer, as in the Newtonian problem. At $W=10^3$ in panel~(b), weaker structures have formed at EICL~II and EICL~IV on either side of $U=c$, while the layer at $U=c$ still dominates. At $W=10^4$ in panel~(c), the balance is reversed: the stress is strongest at the two EICLs, and only a narrow remnant of the layer at $U=c$ survives. The classical critical layer and the EICLs thus coexist over this intermediate range of $W$. By $W=10^8$ in panel~(d), nothing remains at $U=c$, and the stress is confined to EICL~II in the interior and EICL~IV at the wall. The large-$W$ TS instability is therefore organised by the EICLs rather than by the classical critical layer.

At large $W$ the neutral eigenfunction $v$ in the half-channel $0\leqslant y\leqslant 1$ thus has the four-region structure sketched in Figure~\ref{fig:wall_attached_eigen}, which is confirmed by the asymptotic analysis of \S\ref{sec:asymptotics}: the outer region~I ($0\leqslant y<y_{\mathrm{II}}^*$), the interior EICL~II centred at $y=y_{\mathrm{II}}^*$, the outer region~III ($y_{\mathrm{II}}^*<y<y_{\mathrm{IV}}^*$), and the EICL~IV centred at $y=y_{\mathrm{IV}}^*$, which is attached to the wall (\S\ref{sec:matchIV}) and therefore also serves as the wall layer.

Throughout the paper we adopt the small parameter
\begin{equation}
\varepsilon := \frac{1}{\log W},
\label{eq:epsdef}
\end{equation}
where in this notation the estimates above become
\refstepcounter{equation}\label{eq:Xorders}\sublabel{a}{eq:Xorders:a}\sublabel{b}{eq:Xorders:b}\sublabel{c}{eq:Xorders:c}\sublabel{d}{eq:Xorders:d}\sublabel{e}{eq:Xorders:e}%
\begin{equation}
\mathcal{X}_4 = O\!\left(\varepsilon^{-1/2}\right),
\qquad
\mathcal{X}_3 = O\!\left(\varepsilon^{-1/2}\right),
\qquad
\mathcal{X}_2 = O\!\left(e^{1/\varepsilon}\right),
\tag{\theequation\textit{a}--\textit{c}}
\end{equation}
\begin{equation}
\mathcal{X}_1 = O\!\left(e^{1/\varepsilon}\right)
\qquad\text{and}\qquad
\mathcal{X}_0 = O\!\left(e^{1/\varepsilon}\right)
+ O\!\left(\varepsilon\, e^{1/\varepsilon}\right),
\tag{\theequation\textit{d}--\textit{e}}
\end{equation}
and the thickness of the internal layers, obtained by balancing the fourth-derivative term against the second-derivative one, is
\begin{equation}
\delta
=
W^{-1/3}(\log W)^{1/6}
=
\varepsilon^{-1/6}e^{-1/(3\varepsilon)},
\label{eq:deltadef}
\end{equation}
which is exponentially small in $\varepsilon$. For any fixed integers $m$ and $n$, $\delta=o\!\left(\varepsilon^m\log^n\varepsilon\right)$, so $\delta$ is smaller than every asymptotic order retained in \S\ref{sec:asymptotics}.


\section{The asymptotics of the TS instability}
\label{sec:asymptotics}

To investigate the $W\to\infty$ asymptotics of the TS instability, we construct matched asymptotic solutions for the neutral eigenfunction, guided by the scalings~\eqref{eq:balance} and four-region structure in Figure~\ref{fig:wall_attached_eigen}. For clarity, we do not expand every quantity in $\varepsilon$ from the beginning. Instead, the outer and inner solutions are first matched at the two EICLs, and only the outer coefficients that determine the leading-order properties are then expanded.

In \S\ref{sec:outer} we obtain the outer equation and its Frobenius solutions about the EICLs. Then in \S\ref{sec:inner} we derive the inner equation and its general solution. Matching across EICL~II in \S\ref{sec:matchII} connects the two outer regions, and matching at EICL~IV in \S\ref{sec:matchIV} imposes the wall conditions. These steps give one relation between the outer Frobenius coefficients and the inner-layer functions. In \S\ref{sec:expansion} we then expand this relation into the solvability conditions, and in \S\ref{sec:solve} we solve only the outer orders needed to evaluate them. Finally, \S\ref{sec:solved} closes the problem by determining the leading-order properties of the neutral curve.

\subsection{Outer solution}
\label{sec:outer}

\subsubsection{The outer equation}
\label{sec:outerequation}

The outer solution holds in regions~I and~III of Figure~\ref{fig:wall_attached_eigen}, away from the two EICLs. Both regions obey the same equation and are connected by the EICL~II matching in \S\ref{sec:matchII}. The integral constants are fixed in region~I by the normalisation and the centreline symmetry,
\begin{equation}
v_{\mathrm{outer}}(0)=1,
\qquad Dv_{\mathrm{outer}}(0)=0.
\label{eq:outercentreline}
\end{equation}

Substituting the coefficients \eqref{eq:x4}--\eqref{eq:x0} into \eqref{eq:OSform} and dividing by $W$ gives the outer equation, the second-order problem
\begin{equation}
\left[ M_2D^2 +M_1D +M_0 \right]
v_{\mathrm{outer}}= \eps \kappa M_2\, v_{\mathrm{outer}},
\label{eq:outerreduced}
\end{equation}
where the neglected terms, including the $D^4$ and $D^3$ terms, are $O\big(\sqrt{\log W}/W=e^{-1/\eps}/\sqrt{\eps}\big)$ in the outer regions, and we need to only work to $O(\eps)$.

Two identities simplify this equation:
\refstepcounter{equation}\label{eq:outeridentities}\sublabel{a}{eq:inneridentity}\sublabel{b}{eq:M0identity}%
\begin{equation}
M_1=DM_2-\frac{M_2DU}{U-c}
\qquad\text{and}\qquad
M_0=-D\left(\frac{M_2DU}{U-c}\right),
\tag{\theequation\textit{a}--\textit{b}}
\end{equation}
which allows the leading order outer equation to be written as
\begin{equation}
D\left[M_2(U-c)D\left(\frac{v_{\mathrm{outer}}}{U-c}\right)\right]=0.
\label{eq:outerderivative}
\end{equation}

Since $M_2(U-c)$ is smooth and nonzero at $U=c$ (away from the centreline), $v_{\mathrm{outer}}/(U-c)$ satisfies an equation that is regular at $U=c$ and as a result, $v_{\mathrm{outer}}$ has to vanish there.
The classical critical layer is thus no longer a singular point of the reduced problem, as Figure~\ref{fig:trace_eigen}(d) shows, but now a zero for $v_{\mathrm{outer}}$. The singularities instead occur where $M_2=0$, which gives the two EICLs.

\subsubsection{Frobenius solution}
\label{sec:frobenius}

We now apply the Frobenius method directly to \eqref{eq:outerreduced} around the zeros of $M_2$. The calculation is the same at both zeros, so $y^*$ denotes either position $y_{\mathrm{II}}^*$ or $y_{\mathrm{IV}}^*$. Dividing \eqref{eq:outerreduced} by $M_2$ and using the identities~\eqref{eq:outeridentities} casts it into the standard form,
\refstepcounter{equation}\label{eq:frobform}\sublabel{a}{eq:frobform:a}%
\begin{equation}
D^2v_{\mathrm{outer}}+P\,Dv_{\mathrm{outer}}+Q\,v_{\mathrm{outer}}=0,
\tag{\theequation\textit{a}}
\end{equation}
where
\sublabel{b}{eq:frobform:b}\sublabel{c}{eq:frobform:c}\sublabel{b--c}{eq:PQidentities}
\begin{equation}
P:=\frac{DM_2}{M_2}-\frac{DU}{U-c}
\qquad\text{and}\qquad
Q:=-\frac{DM_2}{M_2}\frac{DU}{U-c}-D\left(\frac{DU}{U-c}\right){-\varepsilon\kappa}.
\tag{\theequation\textit{b}--\textit{c}}
\end{equation}

Since $M_2$ has a simple zero at $y^*$, $DM_2/M_2=1/(y-y^*)+O(1)$, while $DU/(U-c)$ is regular there because $U\ne c$. Hence \eqref{eq:PQidentities} gives
\begin{equation}
{P=\frac{1}{y-y^*}+O(1),
\qquad
Q=O\!\left(\frac{1}{y-y^*}\right).}
\label{eq:PQseries}
\end{equation}

Substituting the Frobenius ansatz
\begin{equation}
v_{\mathrm{outer}}
=\sum_{n=0}^{\infty}a_n(y-y^*)^{n+r},
\qquad a_0\ne0,
\label{eq:frobansatz}
\end{equation}
into \eqref{eq:frobform:a} and collecting the lowest power of $y-y^*$ gives the indicial equation $r^2=0$. The repeated root gives one analytic solution and a second with a logarithm. Normalising the analytic solution to unity at $y^*$, their leading terms are
\refstepcounter{equation}\sublabel{a}{eq:v1local}\sublabel{b}{eq:v2local}%
\begin{equation}
{v_1=1+O\!\left(y-y^*\right),
\qquad
v_2=\log\left(y-y^*\right)+O\!\left(\left(y-y^*\right)\log\left(y-y^*\right)\right),}
\tag{\theequation\textit{a}--\textit{b}}
\end{equation}
which are all that the matching requires below.

\begin{figure}
\centerline{\includegraphics[width=0.65\linewidth]{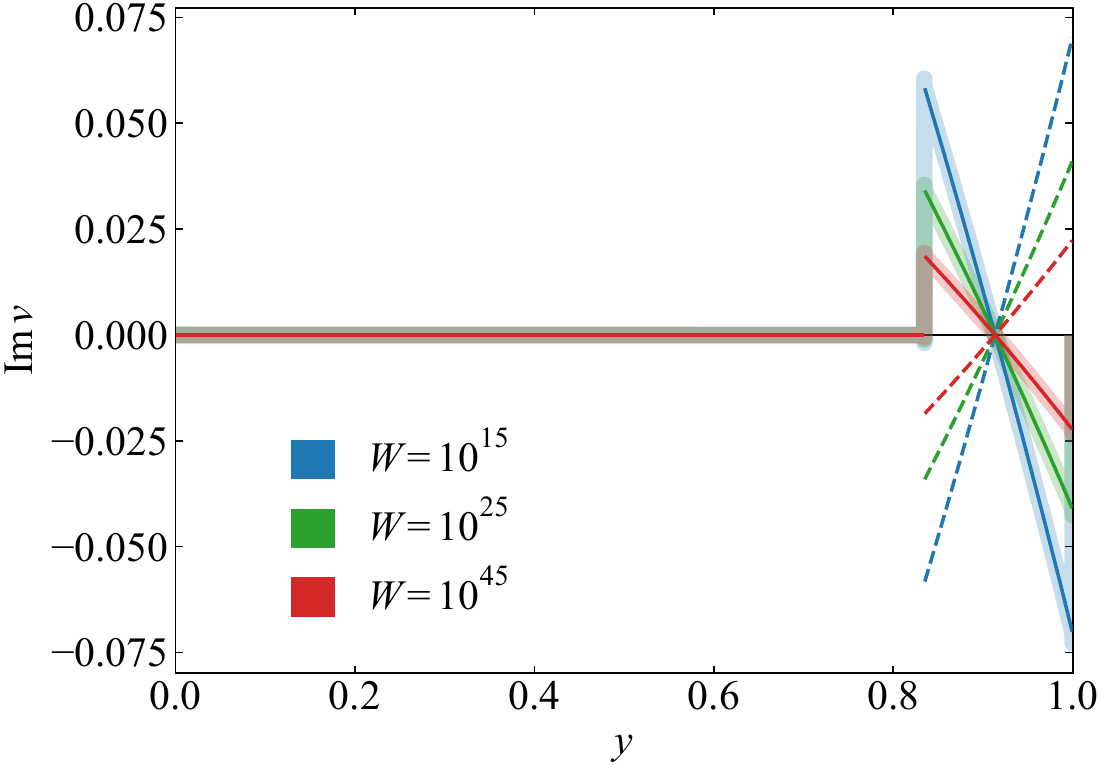}}
\caption{Imaginary part of the neutral TS eigenfunction, normalised by $v(0)=1$, at $\beta=0.9$ and $W=10^{15}$ (blue), $10^{25}$ (green) and $10^{45}$ (red). Thick translucent lines show the numerical eigenfunctions. Thin lines show the outer equation \eqref{eq:outerreduced} integrated from the centreline with $Dv(0)=0$ and the numerical properties of the neutral curve at each $W$, and continued across EICL~II (according to the matching in \S\ref{sec:matchII}) through the upper (solid) or lower (dashed) half $y$-plane, giving $\log\left(y-y^*\right)=\log\left|y-y^*\right|+i\pi$ or $-i\pi$ for $y<y^*$. The results show that only the $+i\pi$ branch \eqref{eq:branch} of $\log\left(y-y^*\right)$ agrees with the numerical eigenfunctions.}
  \label{fig:imv}
\end{figure}

Before using this Frobenius basis on either side of a singular point, we must specify how its logarithm is continued. Figure~\ref{fig:imv} shows that the numerical eigenfunction is real below EICL~II and acquires an imaginary part above it, which the outer solution reproduces only when continued through the upper half $y$-plane (the lower half plane giving the opposite sign as shown in the figure). Henceforth we continue across the upper half plane
\begin{equation}
\log \left( {y - y^*} \right)  = \log \left| y - y^* \right| + i\pi \qquad (y<y^*).
\label{eq:branch}
\end{equation}
%
The complete local Frobenius solution of equation~\eqref{eq:frobform} is
\begin{equation}
v_{\mathrm{outer}}\,=\,C_1v_1+C_2v_2
\,=\,
C_1+C_2\log(y-y^*)
+O\!\left((y-y^*)\log(y-y^*)\right),
\label{eq:outerlocal}
\end{equation}
where there is one pair $\left(C_1^{\sigma},C_2^{\sigma}\right)$ for each side of EICL~II and for the channel side of the wall-attached EICL~IV, with $\sigma\in\left\{\mathrm{II}-,\mathrm{II}+,\mathrm{IV}-\right\}$, in which $-$ and $+$ denote the sides $y<y^*$ and $y>y^*$.
These are coefficients of the outer solution and retain the dependence on $\varepsilon$.

\begin{figure}
\centerline{\includegraphics[width=0.95\linewidth]{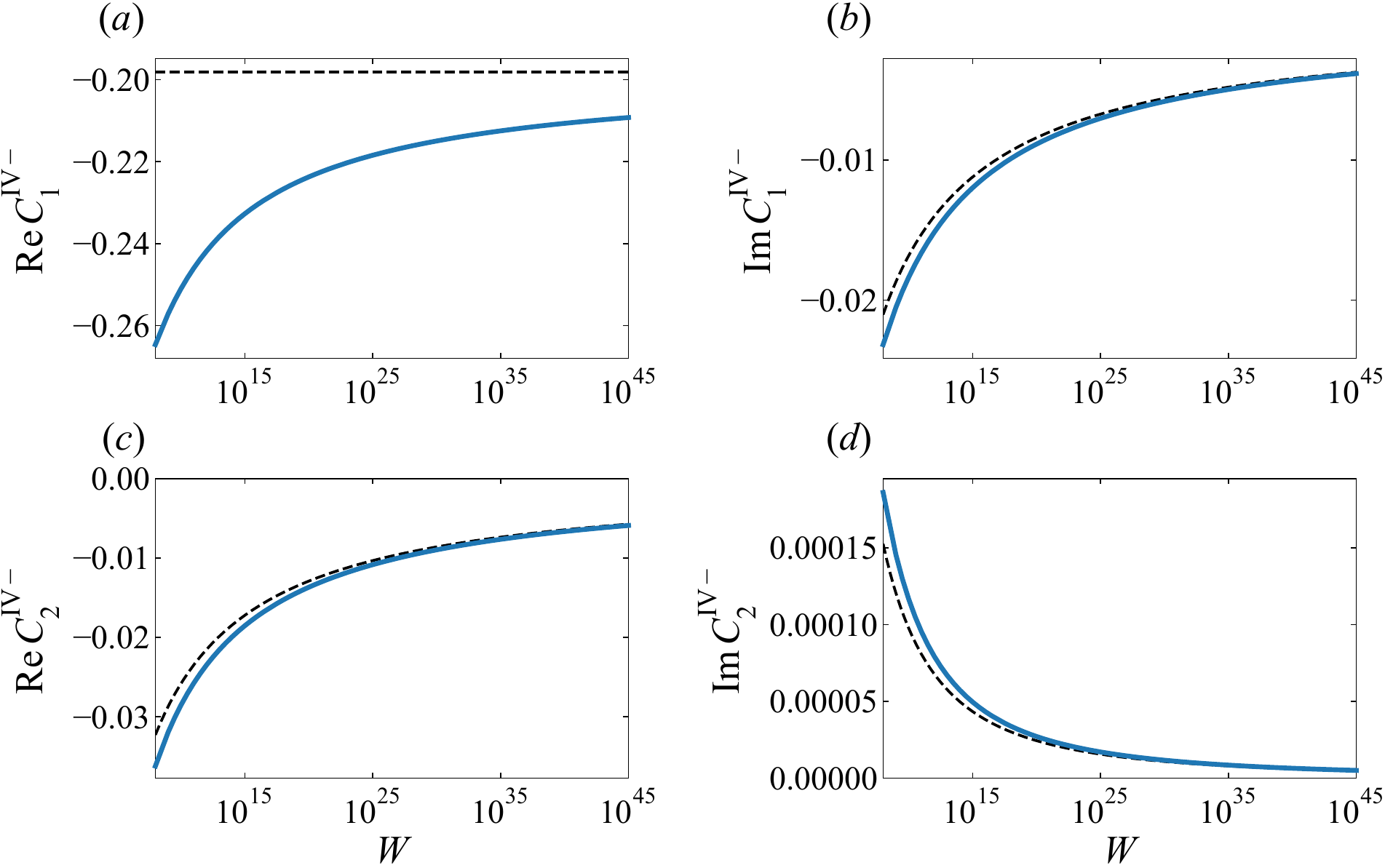}}
  \caption{Real and imaginary parts of the outer Frobenius coefficients at the wall, $C_1^{\mathrm{IV}-}$ and $C_2^{\mathrm{IV}-}$, along the neutral curve at $\beta=0.9$. Solid lines are computed from the numerical eigenfunction normalised by $v(0)=1$, and dashed lines are the leading asymptotic predictions of \S\ref{sec:solve}, namely (a) $\mathrm{Re}\,C_1^{\mathrm{IV}-}\to C_{1,0}^{\mathrm{IV}-}=-c_0/(1-c_0)=-0.1982$ from \eqref{eq:C10}; (b) $\mathrm{Im}\,C_1^{\mathrm{IV}-}\sim\varepsilon\,\mathrm{Im}\,C_{1,1}^{\mathrm{IV}-}=-0.3873\,\varepsilon$ from \eqref{eq:C11}; (c) $\mathrm{Re}\,C_2^{\mathrm{IV}-}\sim\varepsilon\,C_{2,1}^{\mathrm{IV}-}=-3c_0\varepsilon/(1-c_0)=-0.5945\,\varepsilon$ from \eqref{eq:C21target}; (d) $\mathrm{Im}\,C_2^{\mathrm{IV}-}\sim\varepsilon^2\,\mathrm{Im}\,C_{2,2}^{\mathrm{IV}-}=0.05178\,\varepsilon^2$ from \eqref{eq:C22}. The panels show that the real and imaginary parts of the Frobenius coefficients have different orders, from $O(1)$ to $O\!\left(\varepsilon^2\right)$, so that they are expanded order by order in \S\ref{sec:expansion} to obtain the solvability conditions.}
  \label{fig:C1C2}
\end{figure}

Figure~\ref{fig:C1C2} shows the wall-side coefficients extracted from the numerical eigenfunctions along the neutral curve. Their real and imaginary parts are of different orders in $\varepsilon$, with $\operatorname{Re}C_1^{\mathrm{IV}-}$ approaching a nonzero constant, $\operatorname{Im}C_1^{\mathrm{IV}-}$ and $\operatorname{Re}C_2^{\mathrm{IV}-}$ being $O(\varepsilon)$, and $\operatorname{Im}C_2^{\mathrm{IV}-}$ being $O\!\left(\varepsilon^2\right)$. The dashed lines are the predictions obtained later in \S\ref{sec:solve}. These different sizes show why $C_1$ and $C_2$ must eventually be resolved into orders, since their leading values alone do not determine the neutral parameters. For simplicity, however, we resolve them only after the matching is complete (\S\ref{sec:expansion}). Then we introduce the inner coordinate of either EICL, in order to rewrite \eqref{eq:outerlocal} in the inner field and compare it with the inner solution in \S\ref{sec:matchII} and \S\ref{sec:matchIV}. The inner coordinate is
\begin{equation}
\tilde y:=\frac{y-y^*}{{\delta}},
\label{eq:innercoord}
\end{equation}
where $y^*$ is the location of the EICL, about which \eqref{eq:outerlocal} is also written. Substituting \eqref{eq:innercoord} into the logarithm of \eqref{eq:outerlocal} splits it into three pieces,
\begin{equation}
\log(y-y^*)={\log\delta+\log\tilde y=}-\frac1{3\varepsilon}-\frac16\log\varepsilon+\log\tilde y,
\label{eq:logsplit}
\end{equation}
so that, with the remaining terms of \eqref{eq:outerlocal} exponentially small in the inner coordinate, the outer solution becomes
\begin{equation}
v_{\mathrm{outer}}=
C_1-\frac{C_2}{3\varepsilon}-\frac{C_2}{6}\log\varepsilon
+C_2\log\tilde y
+O\!\left({\delta/\varepsilon}\right).
\label{eq:vouterinner}
\end{equation}

\subsection{Inner solution}
\label{sec:inner}

The inner solution is the solution inside the two EICLs, regions~II and~IV of Figure~\ref{fig:wall_attached_eigen}, where the inner coordinate $\tilde y$ in \eqref{eq:innercoord} is $O(1)$. Within a layer, substituting $D=\delta^{-1}\tilde D$ into \eqref{eq:OSform} and using ${\left.M_1\right|_{y=y^*}}={\left.DM_2\right|_{y=y^*}}$ from \eqref{eq:inneridentity} gives the inner equation
\begin{equation}
M_4\tilde D^4\tilde v
+\left.DM_2\right|_{y=y^*}
\left(\tilde y\tilde D^2+\tilde D\right)\tilde v=0.
\label{eq:innerunexpanded}
\end{equation}

All other terms, namely the higher Taylor terms of the coefficients about $y^*$ and the $\mathcal{X}_3$ and $\mathcal{X}_0$ terms of \eqref{eq:OSform}, are smaller by a factor of $\delta$ and so are neglected.
The same inner equation applies at both layers, with the coefficients evaluated at $y^*=y_{\mathrm{II}}^*$ or $y_{\mathrm{IV}}^*$. It can be rearranged as
\begin{equation}
\tilde D\left[M_4\tilde D^3\tilde v+\left.DM_2\right|_{y=y^*}\tilde y\tilde D\tilde v\right]=0,
\end{equation}
and integrating once gives
\begin{equation}
M_4\tilde D^3\tilde v+\left.DM_2\right|_{y=y^*}\tilde y\tilde D\tilde v=\mathcal C\left.DM_2\right|_{y=y^*},
\label{eq:firstintegral}
\end{equation}
where the constant of integration is written as $\mathcal C\left.DM_2\right|_{y=y^*}$ so that $\mathcal C$ is the coefficient of $S$ in the general solution \eqref{eq:Psigeneral} below. Dividing \eqref{eq:firstintegral} by $M_4$ gives
\begin{equation}
\tilde D^2\left(\tilde D\tilde v\right)-\lambda^3\tilde y\,\tilde D\tilde v=-\lambda^3\,\mathcal C,
\end{equation}
where
\begin{equation}
\lambda^3:=-\frac{\left.DM_2\right|_{y=y^*}}{M_4}
=-i\,\frac{16{\sqrt{\kappa}}\left(1-\beta\right)y^*\left(1+{y^*}^2-c\right)}{\beta\left(1-{y^*}^2-c\right)^2},
\label{eq:lambdadef}
\end{equation}
in which $\Gamma$ has been eliminated with ${\left.M_2\right|_{y=y^*}}=0$. In terms of $\lambda\tilde y$, this reads
\begin{equation}
\frac{d^2\left(\tilde D\tilde v\right)}{d\left(\lambda\tilde y\right)^2}-\lambda\tilde y\,\tilde D\tilde v=-\lambda\,\mathcal C,
\label{eq:Airystd}
\end{equation}
which is the standard inhomogeneous Airy equation for $\tilde D\tilde v$, whose general solution consists of Airy-type and Scorer-type functions \citep[\S9.2, \S9.7 and \S9.12]{dlmf}. Since $M_4$ in \eqref{eq:x4:b} is purely imaginary, $\lambda^3$ lies on the negative imaginary axis, and we take
\begin{equation}
\lambda=\left|\lambda\right|e^{-i\pi/6}.
\label{eq:lambdaphase}
\end{equation}

The homogeneous solutions of \eqref{eq:Airystd} are therefore
\refstepcounter{equation}\label{eq:h1h2def}\sublabel{a}{eq:h1h2def:a}\sublabel{b}{eq:h1h2def:b}\sublabel{c}{eq:h1h2def:c}%
\begin{equation}
f_1(\tilde y)=Ai\!\left(\lambda\tilde y\right)
\qquad\text{and}\qquad
f_2(\tilde y)=Ai\!\left(e^{-2i\pi/3}\lambda\tilde y\right),
\tag{\theequation\textit{a}--\textit{b}}
\end{equation}
built from the Airy function $Ai$, and, since the Scorer function $Gi$ satisfies \eqref{eq:Airystd} with right-hand side $-1/\pi$, a particular solution is $\mathcal C s$, with
\begin{equation}
s(\tilde y)=\pi\lambda\,\widehat{Gi}\!\left(\lambda\tilde y\right).
\tag{\theequation\textit{c}}
\end{equation}

Here $\widehat{Gi}:=Gi-i\,Ai$ removes the exponentially large piece $i\,Ai$ that $Gi$ carries on the ray $\arg\left(\lambda\tilde y\right)=5\pi/6$ reached as $\tilde y\to-\infty$, so that $\widehat{Gi}\left(\lambda\tilde y\right)\sim1/\left(\pi\lambda\tilde y\right)$ and hence $s\sim1/\tilde y$ at both ends, as required by the matching of \S\ref{sec:matchII}. Since $Ai$ decays exponentially when the phase of its argument is below $\pi/3$ in magnitude and grows exponentially otherwise, $f_1$, whose argument has phase $-\pi/6$ as $\tilde y\to+\infty$ and $5\pi/6$ as $\tilde y\to-\infty$, decays at the positive end and grows at the negative end, and $f_2$ does the reverse. Their primitives are
\refstepcounter{equation}\label{eq:sSdef}\sublabel{a}{eq:sSdef:a}\sublabel{b}{eq:sSdef:b}\sublabel{c}{eq:sSdef:c}%
\begin{equation}
F_1(\tilde y)=\int_{+\infty}^{\tilde y}f_1(t)\,dt,
\qquad
F_2(\tilde y)=\int_{-\infty}^{\tilde y}f_2(t)\,dt,
\tag{\theequation\textit{a}--\textit{b}}
\end{equation}
\begin{equation}
S(\tilde y):=\lim_{R\to\infty}\left[\int_{-R}^{\tilde y}s(t)\,dt+\log R+i\pi\right],
\tag{\theequation\textit{c}}
\end{equation}
where $F_1$ and $F_2$ tend to zero at their lower limits because $f_1$ and $f_2$ decay there, and $S$ is regularised because $s\sim1/\tilde y$. Its limits, $S\to\log\left|\tilde y\right|+i\pi$ as $\tilde y\to-\infty$ and $S\to\log\tilde y$ as $\tilde y\to+\infty$, supply precisely the branch change in \eqref{eq:branch}. Solving \eqref{eq:Airystd} for $\tilde D\tilde v$ and integrating once more, the general solution is
\refstepcounter{equation}\label{eq:Psigeneral}\sublabel{a}{eq:Psigeneral:a}\sublabel{b}{eq:Psigeneral:b}%
\begin{equation}
\tilde v=\mathcal A F_1+\mathcal B F_2+\mathcal C S+\mathcal D,
\qquad
\tilde D\tilde v=\mathcal A f_1+\mathcal B f_2+\mathcal C s,
\tag{\theequation\textit{a}--\textit{b}}
\end{equation}
where $\mathcal A$, $\mathcal B$, $\mathcal C$ and $\mathcal D$ are integration constants, and the asymptotic behaviours of these functions are collected together in Table~\ref{tab:hhss}.

%
%
\begin{table}
  \centering
  \begin{tabular}{ccc}
    \toprule
    & $\tilde y\to-\infty$ & $\tilde y\to+\infty$\\
    \midrule
    $f_1$ & $\to\infty$ & $\to0$\\
    $F_1$ & $\to\infty$ & $\to0$\\
    $f_2$ & $\to0$ & $\to\infty$\\
    $F_2$ & $\to0$ & $\to\infty$\\
    $s$ & $\sim 1/\tilde y$ & $\sim1/\tilde y$\\
    $S$ & $\to\log\left|\tilde y\right|+i\pi$ & $\to\log\tilde y$\\
    \bottomrule
  \end{tabular}
\caption{Asymptotic behaviour of the inner-layer functions in \eqref{eq:h1h2def} and \eqref{eq:sSdef}.}
  \label{tab:hhss}
\end{table}

\subsection{Matching at EICL II}
\label{sec:matchII}

The interior EICL separates outer regions~I and~III, so the matching is two-sided and has no wall conditions. Excluding exponential growth at both ends sets $\mathcal A=\mathcal B=0$, leaving
\begin{equation}
\tilde v=\mathcal C S+\mathcal D.
\label{eq:IIpair}
\end{equation}

Matching its logarithmic and constant terms to \eqref{eq:vouterinner} gives on either side
\refstepcounter{equation}\label{eq:IImatch}\sublabel{a}{eq:IImatch:a}\sublabel{b}{eq:IImatch:b}%
\begin{equation}
\mathcal C=C_2,
\qquad
\mathcal D=C_1-\frac{C_2}{3\varepsilon}-\frac{C_2}{6}\log\varepsilon.
\tag{\theequation\textit{a}--\textit{b}}
\end{equation}

The same pair $(\mathcal C,\mathcal D)$ serves both sides, and hence
\begin{equation}
C_1^{\mathrm{II}-}=C_1^{\mathrm{II}+},
\qquad C_2^{\mathrm{II}-}=C_2^{\mathrm{II}+}.
\label{eq:IIcontinuity}
\end{equation}

Matching across EICL~II shows that regions~I and~III share one outer solution fixed by the centreline conditions and continued through the upper half $y$-plane across EICL~II. This gives $v_{\mathrm{outer}}$ an imaginary part above ($y > y_{\mathrm{II}}^*$) EICL~II (Figure~\ref{fig:imv}), because $\log\left(y-y_{\mathrm{II}}^*\right)$ carries the $+i\pi$ branch for $y<y_{\mathrm{II}}^*$.

\subsection{Matching at EICL IV}
\label{sec:matchIV}

\begin{figure}
\centerline{\includegraphics[width=0.55\linewidth]{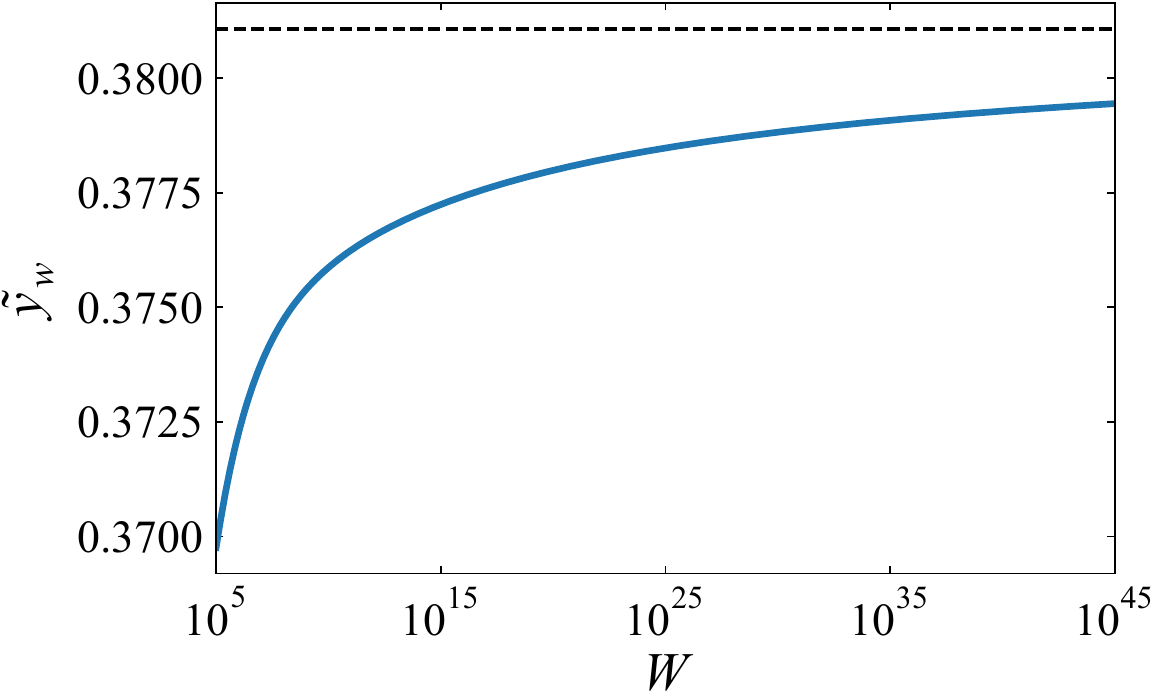}}
  \caption{Wall position in the inner coordinate of EICL~IV, $\tilde y_w$ in \eqref{eq:eta0def}, along the neutral curve at $\beta=0.9$ (solid), computed from the numerical $c$ and $\Gamma$, and its leading-order value $\tilde y_{w,0}=0.3811$ (dashed). Since $\tilde y_w$ remains $O(1)$ and approaches $\tilde y_{w,0}$, EICL~IV is attached to the wall and also serves as the wall layer.}
  \label{fig:wall_eicl_location}
\end{figure}

EICL~IV connects outer region~III to the wall. Figure~\ref{fig:wall_eicl_location} shows the wall position $\tilde y_w$ in the inner coordinate~\eqref{eq:innercoord} of EICL~IV along the numerical neutral curve, which stays positive and $O(1)$ and increases slowly towards $0.3811$, the leading-order value determined in \S\ref{sec:solved}. This is the numerical evidence that EICL~IV is attached to the wall, its centre lying within its own thickness of the wall. The wall therefore lies at the $O(1)$ inner position
\begin{equation}
\tilde y_w:=\frac{1-y_{\mathrm{IV}}^*}{{\delta}}
=\tilde y_{w,0}+O(\varepsilon\log\varepsilon),
\label{eq:eta0def}
\end{equation}
where $\tilde y_{w,0}>0$, with
$\tilde y_{w,0}=0.3811$ for $\beta=0.9$. The slow approach reflects the $O(\varepsilon\log\varepsilon)$ correction in \eqref{eq:eta0def}.
Matching towards region~III excludes the exponentially growing $F_1$ term. Equations~\eqref{eq:Psigeneral} and \eqref{eq:vouterinner} then give
\begin{equation}
\tilde v=\mathcal B F_2+C_2^{\mathrm{IV}-}S
+C_1^{\mathrm{IV}-}-\frac{C_2^{\mathrm{IV}-}}{3\varepsilon}
-\frac{C_2^{\mathrm{IV}-}}6\log\varepsilon.
\label{eq:IVunexpanded}
\end{equation}

At the wall, the no-slip conditions require
\refstepcounter{equation}\label{eq:wallBC}\sublabel{a}{eq:wallBC:a}\sublabel{b}{eq:wallBC:b}%
\begin{equation}
\left.\tilde v\right|_{\tilde y=\tilde y_w}=0
\qquad\text{and}\qquad
\left.\tilde D\tilde v\right|_{\tilde y=\tilde y_w}=0.
\tag{\theequation\textit{a}--\textit{b}}
\end{equation}

Differentiating \eqref{eq:IVunexpanded}, the derivative condition \eqref{eq:wallBC:b} gives
\begin{equation}
\mathcal B=-C_2^{\mathrm{IV}-}\frac{s(\tilde y_w)}{f_2(\tilde y_w)},
\label{eq:Bwall}
\end{equation}
whose denominator is nonzero, since the zeros of $Ai$ are real whereas the argument of $f_2$ is not. Substituting \eqref{eq:Bwall} into \eqref{eq:wallBC:a} then gives
\begin{equation}
C_1^{\mathrm{IV}-}=C_2^{\mathrm{IV}-}
\left[
\frac{s(\tilde y_w)F_2(\tilde y_w)}{f_2(\tilde y_w)}-S(\tilde y_w)
+ \frac1{3\varepsilon}+\frac16\log\varepsilon
\right].
\label{eq:C1C2exact}
\end{equation}

The relation \eqref{eq:C1C2exact} also explains the unconventional $O\big(1/\sqrt{\log W}\big)$ scaling of $k$. In it $C_1^{\mathrm{IV}-}=O(1)$ and $C_2^{\mathrm{IV}-}=O(k^2)$, whereas the bracket grows like $1/(3\varepsilon)$, so the two sides balance only if $k^2=O(\varepsilon)$. The detailed derivation is given in Appendix~\ref{app:kscaling}.

We therefore evaluate $C_1^{\mathrm{IV}-}$ and $C_2^{\mathrm{IV}-}$ in \eqref{eq:C1C2exact} to the order needed to fix the leading-order properties. In \S\ref{sec:expansion} we expand them in $\varepsilon$ to obtain the solvability condition, and in \S\ref{sec:solve} we solve only the outer orders that determine them.

\subsection{Expanding the matching relation: the solvability conditions}
\label{sec:expansion}
\label{sec:matchingorders}

We first fix the orders on which the properties are expanded. The lowest logarithmic order is $\varepsilon\log\varepsilon$, since every $\log\varepsilon$ enters through the term $C_2^{\mathrm{IV}-}\log\varepsilon/6$ of \eqref{eq:C1C2exact} and so carries the factor $\varepsilon$ from $k^2$. The constants are therefore expanded as
\begin{subequations}
\label{eq:ladders}
\begin{equation}
c = c_0+\varepsilon\log\varepsilon\,c_{\ell}+\varepsilon\,c_1
+{o\!\left(\varepsilon\right)},
\end{equation}
\begin{equation}
\Gamma = \Gamma_0+\varepsilon\log\varepsilon\,\Gamma_{\ell}
+\varepsilon\,\Gamma_1
+{o\!\left(\varepsilon\right)},
\end{equation}
\begin{equation}
k^2 = {\varepsilon\kappa=}\,\varepsilon\,\kappa_1
+\varepsilon^2\log\varepsilon\,\kappa_{\ell}
+\varepsilon^2\kappa_2+o\!\left(\varepsilon^2\right).
\end{equation}
\end{subequations}

These blocks simplify once the position of EICL~IV is used. This layer is attached to the wall: its centre $y_{\mathrm{IV}}^*$ lies a distance $O\!\left(\delta\right)$ inside the channel (\S\ref{sec:matchIV}), smaller than every retained order, so $M_2$ vanishes at $y=1$. Hence
\begin{equation}
\Gamma= \frac{8\left(1-\beta\right)}{c^2},
\label{eq:gamma_relation}
\end{equation}
which relates $\Gamma$ to the phase speed order by order, giving $\Gamma_0=8(1-\beta)/c_0^2$ at leading order.

Expanding the coefficients $C_1^{\mathrm{IV}-}$ and $C_2^{\mathrm{IV}-}$ in \eqref{eq:C1C2exact} gives
\begin{equation}
C_1^{\mathrm{IV}-} = C_{1,0}^{\mathrm{IV}-}+\varepsilon\log\varepsilon\,C_{1,{\ell}}^{\mathrm{IV}-}+\varepsilon\,C_{1,1}^{\mathrm{IV}-}
+{o\!\left(\varepsilon\right)},
\label{eq:C1expand}
\end{equation}
\begin{equation}
C_2^{\mathrm{IV}-} = \varepsilon\,C_{2,1}^{\mathrm{IV}-}
+\varepsilon^2\log\varepsilon\,C_{2,{\ell}}^{\mathrm{IV}-}
+\varepsilon^2C_{2,2}^{\mathrm{IV}-}+o\!\left(\varepsilon^2\right),
\label{eq:C2expand}
\end{equation}
where the $O(1)$ and $O(\varepsilon\log\varepsilon)$ terms are absent since $C_2^{\mathrm{IV}-} = O(k^2) = O(\varepsilon)$. These are the expansions of the coefficients shown in Figure~\ref{fig:C1C2}.

When \eqref{eq:C1expand} and \eqref{eq:C2expand} are substituted into \eqref{eq:C1C2exact}, the factor $1/(3\varepsilon)$ lowers the order of every term in $C_2^{\mathrm{IV}-}$. At leading order this gives the first solvability condition
\begin{equation}
C_{1,0}^{\mathrm{IV}-}-\frac13C_{2,1}^{\mathrm{IV}-}=0,
\label{eq:IV0}
\end{equation}
while the $O(\varepsilon\log\varepsilon)$ relation only involves higher-order corrections and is not needed here.

At $O(\varepsilon)$, we obtain the second solvability condition for the leading-order properties
\begin{equation}
\frac{C_{1,1}^{\mathrm{IV}-}-\tfrac13C_{2,2}^{\mathrm{IV}-}}{C_{2,1}^{\mathrm{IV}-}}
=\frac{s(\tilde y_{w,0})F_2(\tilde y_{w,0})}{f_2(\tilde y_{w,0})}
-S(\tilde y_{w,0}),
\label{eq:ratio}
\end{equation}
which is one complex equation linking three outer constants to functions evaluated at the positive real wall position $\tilde y_{w,0}$. Here $\tilde y_w$ has been replaced by $\tilde y_{w,0}$, which does not affect this order, since the bracket in \eqref{eq:C1C2exact} multiplies $C_2^{\mathrm{IV}-}=O(\varepsilon)$, so that the $O(\varepsilon\log\varepsilon)$ difference first enters at $O\!\left(\varepsilon^2\log\varepsilon\right)$, higher than this condition obtained at $O(\varepsilon)$. Likewise, the inner-layer functions in \eqref{eq:ratio} depend on $\beta$, $c$ and $k$ only through $\lambda$ of \eqref{eq:lambdadef}, whose corrections also enter at $O\!\left(\varepsilon^2\log\varepsilon\right)$, so that from this equation onwards they are evaluated, keeping the same symbols, with the leading-order value of $\lambda$ at the wall,
\refstepcounter{equation}\label{eq:lam}\sublabel{a}{eq:lam:a}\sublabel{b}{eq:lam:b}%
\begin{equation}
\lambda_0=\left|\lambda_0\right|e^{-i\pi/6},
\qquad
\left|\lambda_0\right|^3=\frac{16\left(2-c_0\right)\left(1-\beta\right)\sqrt{\kappa_1}}{\beta\,c_0^2}.
\tag{\theequation\textit{a}--\textit{b}}
\end{equation}

The task is thus reduced to the following: determine the outer solution at $O(1)$, $O(\varepsilon)$ and $O\!\left(\varepsilon^2\right)$ from the centreline, where the conditions $v(0)=1$ and $Dv(0)=0$ fix all constants of integration, continue the solution across EICL~II, and read off at the wall the four coefficients $C_{1,0}^{\mathrm{IV}-}$, $C_{1,1}^{\mathrm{IV}-}$, $C_{2,1}^{\mathrm{IV}-}$ and $C_{2,2}^{\mathrm{IV}-}$ required by \eqref{eq:IV0} and \eqref{eq:ratio}.

\subsection{Solving the outer constants for solvability conditions}
\label{sec:solve}

\subsubsection{The outer hierarchy}
\label{sec:hierarchy}

Using the same asymptotic sequences, we expand the outer solution as follows:
\begin{equation}
v_{\mathrm{outer}} = \mathcal{V}_0 + \varepsilon \log \varepsilon\, \mathcal{V}_{\ell} + \varepsilon\, \mathcal{V}_1
+ o\!\left(\varepsilon\right),
\label{eq:Vladder}
\end{equation}
where the solution is needed only through $O(\varepsilon)$, since $C_{2,2}^{\mathrm{IV}-}$ follows from \eqref{eq:C12int:b} without directly solving the outer equation at $O\!\left(\varepsilon^2\right)$ (see \S\ref{sec:solve2}).

Eliminating $\Gamma$ by \eqref{eq:gamma_relation} and substituting the $c$ expansion of \eqref{eq:ladders} into the blocks $M_2$, $M_1$ and $M_0$ gives
\begin{equation}
M_2 = M_{2,0} + \varepsilon\log\varepsilon\, M_{2,{\ell}} + \varepsilon\, M_{2,1}
+ o\!\left(\varepsilon\right),
\label{eq:Mexpand}
\end{equation}
and likewise for $M_1$ and $M_0$. Substituting these and \eqref{eq:Vladder} into \eqref{eq:outerreduced}, the outer equations at $O(1)$ and $O(\varepsilon)$ required by \eqref{eq:IV0} and \eqref{eq:ratio} are
\refstepcounter{equation}\label{eq:Rform}\sublabel{a}{eq:Rform:a}\sublabel{b}{eq:Rform:b}%
\begin{equation}
\left[M_{2,0}D^2+M_{1,0}D+M_{0,0}\right]{\mathcal{V}_0 = 0},
\tag{\theequation\textit{a}}
\end{equation}
\begin{equation}
\left[M_{2,0}D^2+M_{1,0}D+M_{0,0}\right]{\mathcal{V}_1 = R_1},
\tag{\theequation\textit{b}}
\end{equation}
which share the same leading-order operator, with the forcing
\begin{equation}
R_1 = -\left[M_{2,1}D^2+M_{1,1}D+M_{0,1}\right]\mathcal{V}_0
+\kappa_1M_{2,0}\mathcal{V}_0,
\label{eq:R1}
\end{equation}
where the $\kappa_1$ term comes from the retained higher-order term in \eqref{eq:outerreduced} and is responsible for the logarithmic part of $\mathcal{V}_1$.
The leading-order operator  can be  rewritten as a derivative,
\begin{equation}
\left[ {{M_{2,0}}{D^2} + {M_{1,0}}D + {M_{0,0}}} \right](\cdot)
= D\left[ {{M_{2,0}} \left( {U - {c_0}} \right)D\left( {\frac{(\cdot)}{{U - {c_0}}}} \right)} \right],
\label{eq:exactderiv}
\end{equation}
which facilitates its integration.

\subsubsection{The outer constants}
\label{sec:solve0}

At leading order, integrating \eqref{eq:Rform:a} twice gives
\begin{equation}
\mathcal{V}_0 = {K_{1,0}}\left( {U - {c_0}} \right) + {K_{2,0}}\left( {U - {c_0}} \right)\int_0^y {\frac{{1}}{{{M_{2,0}} \left( {U - {c_0}} \right)}}dy_1},
\label{eq:V0general}
\end{equation}
in which the denominator can be rearranged as:
\refstepcounter{equation}\label{eq:quartic}\sublabel{a}{eq:quartic:a}\sublabel{b}{eq:quartic:b}\sublabel{c}{eq:quartic:c}%
\begin{equation}
{M_{2,0}}\left( {U - {c_0}} \right) = \frac{{ - 8}}{{{c_0}^2}}\left( {y + y_{\mathrm{IV},0}^*} \right)\left( {y - y_{\mathrm{IV},0}^*} \right)\left( {y + y_{\mathrm{II},0}^*} \right)\left( {y - y_{\mathrm{II},0}^*} \right),
\tag{\theequation\textit{a}}
\end{equation}
\begin{equation}
y_{\mathrm{II},0}^* = 1-c_0,
\qquad
y_{\mathrm{IV},0}^* = 1,
\tag{\theequation\textit{b}--\textit{c}}
\end{equation}
a quartic whose only zeros on $\left[0,1\right]$ are the two EICLs at leading order.
Evaluating the integral in \eqref{eq:V0general} by partial fractions, the leading outer solution is
\begin{align}
\mathcal{V}_0 ={}&
K_{1,0}\left({U-c_0}\right)
+\frac{K_{2,0}\,c_0\left({U-c_0}\right)}{16(2-c_0)}
\Bigg[
\log\left(y+y_{\mathrm{IV},0}^*\right)
-\log\left(y-y_{\mathrm{IV},0}^*\right)
\nonumber\\
&
\hspace{4cm} +\frac{
\log\left(y-y_{\mathrm{II},0}^*\right)
-\log\left(y+y_{\mathrm{II},0}^*\right)
-i\pi c_0
}{1-c_0}
\Bigg].
\label{eq:V0full}
\end{align}

The integral constants,
\refstepcounter{equation}\label{eq:K0}\sublabel{a}{eq:K0:a}\sublabel{b}{eq:K0:b}%
\begin{equation}
K_{1,0}= \frac{1}{1-c_0}
\qquad{\text{and}}\qquad
K_{2,0} = 0,
\tag{\theequation\textit{a}--\textit{b}}
\end{equation}
follow from the centreline conditions,
$\mathcal{V}_0(0)=1$ and 
$D\mathcal{V}_0(0) = 0$.
The vanishing of $K_{2,0}$ removes the logarithmic solution from $\mathcal{V}_0$, consistent with $C_2^{\mathrm{IV}-}=O(\varepsilon)$. The leading outer solution is therefore
\begin{equation}
\mathcal{V}_0 = \frac{{U-c_0}}{1-c_0} .
\label{eq:V0I}
\end{equation}

Evaluating \eqref{eq:V0I} at $y_{\mathrm{IV},0}^*=1$ gives the leading Frobenius coefficient,
\begin{equation}
C_{1,0}^{\mathrm{IV}-} = \frac{-c_0}{1-c_0},
\label{eq:C10}
\end{equation}
so that the first solvability condition \eqref{eq:IV0} gives
\begin{equation}
C_{2,1}^{\mathrm{IV}-} = 3\,C_{1,0}^{\mathrm{IV}-} = \frac{-3c_0}{1-c_0}.
\label{eq:C21target}
\end{equation}

The next two orders follow the same route, with the details given in Appendix~\ref{app:outer}. Summarising, at $O(\varepsilon)$, integrating \eqref{eq:Rform:b} twice gives the correction $\mathcal{V}_1$ in closed form, and expanding it at the wall gives $C_{1,1}^{\mathrm{IV}-}$ in \eqref{eq:C11} and $C_{2,1}^{\mathrm{IV}-}$ in \eqref{eq:C21}. This $C_{2,1}^{\mathrm{IV}-}$ must equal the value \eqref{eq:C21target} required by the first solvability condition~\eqref{eq:IV0}. The leading wavenumber coefficient $\kappa_1$ is therefore fixed by the leading phase speed $c_0$,
\begin{equation}
{\kappa _1} = \frac{{45{c_0}(2 - {c_0})}}{{5{{(1 - {c_0})}^2} - 1}}.
\label{eq:kappa1}
\end{equation}

At $O\!\left(\varepsilon^2\right)$, only $C_{2,2}^{\mathrm{IV}-}$ is needed. It follows directly from \eqref{eq:C12int:b}, so the outer equation need not be solved at this order, and its imaginary part is given by \eqref{eq:C22} and \eqref{eq:II}.

With $C_{1,1}^{\mathrm{IV}-}$, $C_{2,1}^{\mathrm{IV}-}$ and $C_{2,2}^{\mathrm{IV}-}$ now known in terms of $c_0$, $c_1$, $\kappa_1$ and $\kappa_2$, the left side of the solvability condition~\eqref{eq:ratio} is complete. It remains to evaluate the right side at the wall position and to solve the resulting condition for leading-order parameters (\S\ref{sec:solved}).


\subsection{Closing the problem}
\label{sec:solved}

We now return to the solvability condition \eqref{eq:ratio} with both sides computable. Its imaginary part relates the leading-order phase speed to the inner-layer functions,
\begin{equation}
\frac{{\operatorname{Im} C_{1,1}^{\mathrm{IV}-} - \tfrac{1}{3}\operatorname{Im} C_{2,2}^{\mathrm{IV}-}}}{{C_{2,1}^{\mathrm{IV}-}}} = \operatorname{Im} \left[ {\frac{{s\left( {{\tilde y_{w,0}}} \right)}}{{{f_2}\left( {{\tilde y_{w,0}}} \right)}}{F_2}\left( {{\tilde y_{w,0}}} \right)} - S\left( {{\tilde y_{w,0}}} \right)\right],
\label{eq:imratio}
\end{equation}
where the denominator $C_{2,1}^{\mathrm{IV}-}=-3c_0/\left(1-c_0\right)$ of \eqref{eq:C21target} is real. The real part of \eqref{eq:ratio} contains the higher-order parameters $c_1$ and $\kappa_2$, and is not needed at leading order.

Inserting $C_{1,1}^{\mathrm{IV}-}$ from \eqref{eq:C11}, $C_{2,1}^{\mathrm{IV}-}$ from \eqref{eq:C21target} and $C_{2,2}^{\mathrm{IV}-}$ from \eqref{eq:C22} makes the left side of \eqref{eq:imratio} a function of the leading-order phase speed $c_0$ alone,
\begin{equation}
\Theta({c_0}) := \frac{{\operatorname{Im} C_{1,1}^{\mathrm{IV}-} - \tfrac{1}{3}\operatorname{Im} C_{2,2}^{\mathrm{IV}-}}}{{C_{2,1}^{\mathrm{IV}-}}}
= \pi \left[ {\frac{{{{(1 - {c_0})}^5}{{\left[ {5 - {{(1 - {c_0})}^2}} \right]}^2}}}{{{{\left[ {5{{(1 - {c_0})}^2} - 1} \right]}^2}}} - 1} \right].
\label{eq:Theta}
\end{equation}

The right-hand side of \eqref{eq:imratio} consists of the inner-layer functions, which depend on $c_0$, $\kappa_1$ and $\beta$ only through $\left|\lambda_0\right|$ in \eqref{eq:lam:b}, evaluated at the positive real wall position $\tilde y_{w,0}$, which is not yet determined. These two real quantities combine into a single variable when the inner coordinate is rescaled as
\begin{equation}
z=\left|\lambda_0\right|\tilde y.
\label{eq:lambdaz}
\end{equation}

Substituting \eqref{eq:lam:a} into \eqref{eq:h1h2def} and \eqref{eq:sSdef}, and writing $z_0:=\left|\lambda_0\right|\tilde y_{w,0}>0$ for the rescaled wall position, the bracket on the right-hand side of \eqref{eq:imratio} becomes
\begin{equation}
\frac{{s\left( {{\tilde y_{w,0}}} \right)}}{{{f_2}\left( {{\tilde y_{w,0}}} \right)}}{F_2}\left( {{\tilde y_{w,0}}} \right) - S\left( {{\tilde y_{w,0}}} \right) = \Phi \left( {{z_0}} \right) + \log \left| \lambda_0  \right|,
\label{eq:Phiuniversal}
\end{equation}
where the universal function
\begin{equation}
\Phi \left( z \right) := \pi {e^{ - i\pi /6}}\,\widehat {Gi}\!\left({e^{ - i\pi /6}}z\right)\,
\frac{\int_{ - \infty }^{z} Ai\!\left(e^{-5i\pi/6}\zeta\right)d\zeta }{Ai\!\left(e^{-5i\pi/6}z\right)}
- \mathcal{S}(z),
\label{eq:Phidef}
\end{equation}
with
\begin{equation}
\mathcal{S}(z) := \mathop {\lim }\limits_{R \to \infty } \left[ {\int_{ - R}^z {\pi {e^{ - i\pi /6}}\widehat {Gi}\!\left({e^{ - i\pi /6}}\zeta\right )} {\mkern 1mu}\, d\zeta  + \log R  + i\pi } \right],
\label{eq:SofZ}
\end{equation}
contains no parameter of the problem. All parameter dependence has been concentrated into the two real numbers $\left|\lambda_0\right|$ and $\tilde y_{w,0}$, entering through their product $z_0$ and the purely real additive $\log\left|\lambda_0\right|$. Equation \eqref{eq:imratio} therefore becomes the relation
\begin{equation}
\Theta \left( {{c_0}} \right) = \operatorname{Im} \Phi \left( z_0 \right),
\label{eq:imrel}
\end{equation}
which is a real equation between the leading-order phase speed $c_0$ and the free variable $z_0$.
The neutral threshold is the smallest $Re$ at fixed $W$, which by \eqref{eq:gamma_relation} corresponds to the largest $c_0$. Obtaining $c_0$ then becomes an optimisation problem. The leading-order wavenumber coefficient in \eqref{eq:kappa1} must be positive, which requires
\begin{equation}
{\kappa _1} = \frac{{45{c_0}(2 - {c_0})}}{{5{{(1 - {c_0})}^2} - 1}} > 0
\qquad \Longrightarrow  \qquad 0 < {c_0} < 1 - \frac{1}{{\sqrt 5 }} .
\label{eq:admissible}
\end{equation}

Throughout this window,
\begin{equation}
\Theta '({c_0}) = \pi\, \frac{{{{(1 - {c_0})}^4}\left[ {5 - {{(1 - {c_0})}^2}} \right]\left[ {25{{(1 - {c_0})}^4} - 34{{(1 - {c_0})}^2} + 25} \right]}}{{{{\left[ {5{{(1 - {c_0})}^2} - 1} \right]}^3}}} > 0 ,
\label{eq:Thetaprime}
\end{equation}
so that $\Theta$ increases monotonically in this window.
Hence \eqref{eq:imrel} can be inverted as
\begin{equation}
c_0 = \Theta^{-1}\!\left( \operatorname{Im} \Phi \left( z_0 \right) \right),
\label{eq:c0inverse}
\end{equation}
in which $\Theta^{-1}$ increases. So the largest $c_0$ is attained where $\operatorname{Im}\Phi$ is largest. Numerically, $\operatorname{Im}\Phi$ has a single interior maximum on the positive ray, and the selected state is
\refstepcounter{equation}\label{eq:zstar}\sublabel{a}{eq:zstar:a}\sublabel{b}{eq:zstar:b}\sublabel{c}{eq:zstar:c}%
\begin{equation}
z_0 = z^* := \arg\max_{z>0}\operatorname{Im}\Phi(z),
\tag{\theequation\textit{a}}
\end{equation}
with the result
\begin{equation}
{z^*} = 2.491822148647,
\qquad
\operatorname{Im} \Phi \left( {{z^*}} \right) = 0.68043260759.
\tag{\theequation\textit{b}--\textit{c}}
\end{equation}

Solving the left side,
\begin{equation}
\Theta(c_0) = \pi \left[ {\frac{{{{(1 - {c_0})}^5}{{\left[ {5 - {{(1 - {c_0})}^2}} \right]}^2}}}{{{{\left[ {5{{(1 - {c_0})}^2} - 1} \right]}^2}}} - 1} \right] = 0.68043260759,
\label{eq:c0eq}
\end{equation}
finally delivers the leading-order values of the phase speed $c_0$, the wavenumber coefficient $\kappa_1$ in \eqref{eq:kappa1} and the ratio $\Gamma_0=Re/W$ from \eqref{eq:gamma_relation}:
\refstepcounter{equation}\label{eq:c0final}%
\begin{equation}
c_0 = 0.16539726134,
\quad
\kappa_1 = 5.499707780,
\quad
\Gamma_0 = 292.4376994(1-\beta),
\tag{\theequation\textit{a}--\textit{c}}
\end{equation}
where $\Gamma_0\approx29.24$ for $\beta=0.9$. Both $c_0$ and $\kappa_1$ are independent of $\beta$, which is eliminated from the outer problem by \eqref{eq:gamma_relation} and scaled out of the inner problem through $\left|\lambda_0\right|$. The ratio $\beta$ therefore survives only in $\Gamma_0$ and thus in the threshold $Re\approx292(1-\beta)W$.
This is consistent with Figure~\ref{fig:neutral_curves}(a), where the TS-wave neutral curves for different $\beta$ are parallel at large $W$. A higher $\beta$ gives a lower ratio $\Gamma_0$, in proportion to $1-\beta$.
The values \eqref{eq:c0final} are shown by the dashed lines in Figure~\ref{fig:compare_num_asy}, to which the numerical curve converges.

\begin{figure}
  \centerline{\includegraphics[width=0.95\linewidth]{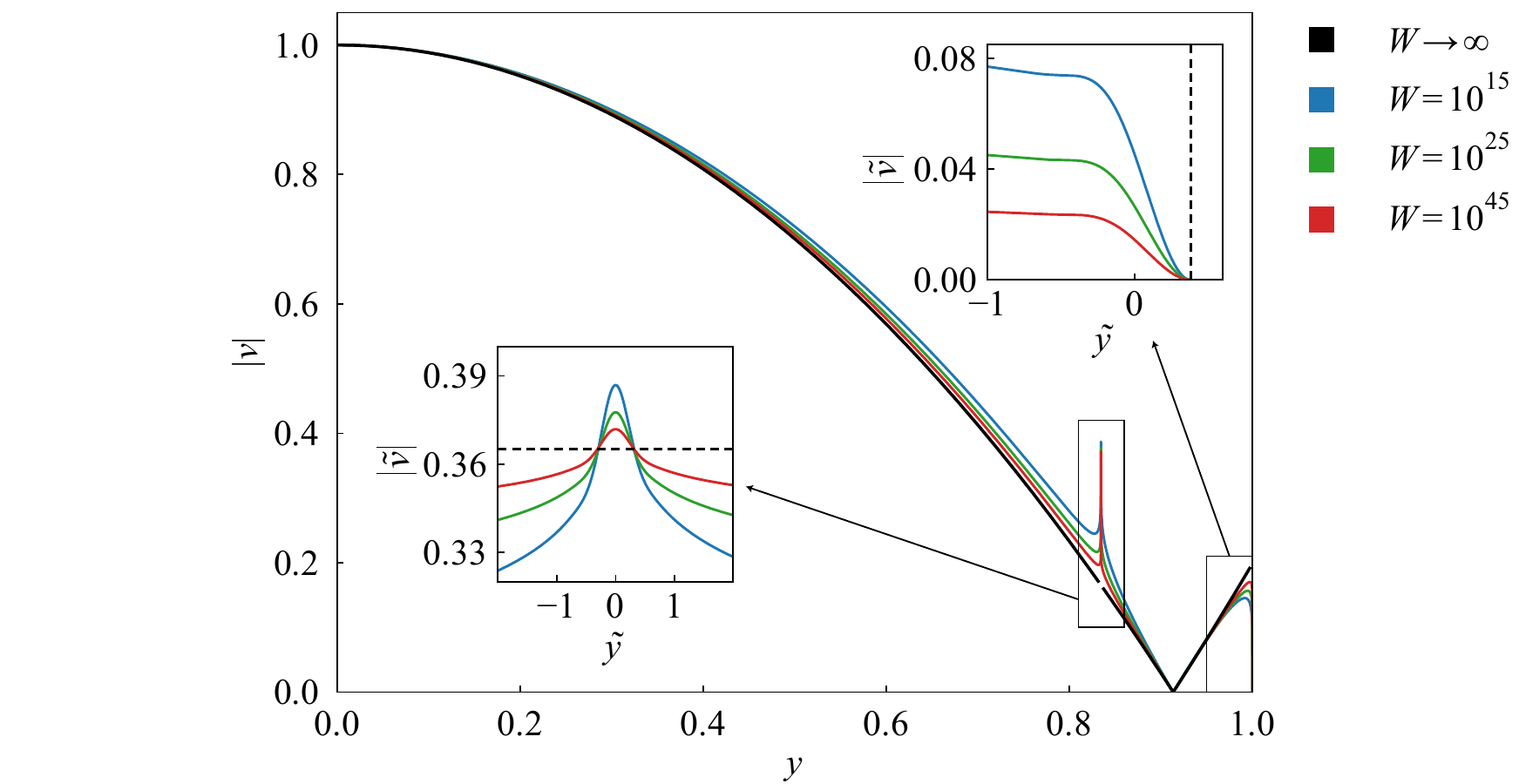}}
\caption{Diagram of the eigenfunction $|v|$ at $\beta=0.9$. Coloured curves: numerical eigenfunctions at $W=10^{15}$ (blue), $10^{25}$ (green) and  $10^{45}$ (red). Black curve: the $W\to\infty$ limit of the eigenfunction, equivalently, the leading outer solution $\mathcal{V}_0=(U-c_0)/(1-c_0)$.
The insets enlarge the two boxed regions against the inner coordinate $\tilde y=(y-y^*)/\delta$ of each layer, centred on the actual layer position $y^*$. Near $y_{\mathrm{II}}^*$ (left inset) the numerical eigenfunctions develop a spike whose height falls, as $W$ increases, towards the finite limit $0.3651$ (dashed line). Across the wall-attached EICL (right inset) $|\tilde v|=O(\varepsilon)$ by \eqref{eq:IVinner}. It decreases towards zero as $W$ increases and vanishes at the wall, $\tilde y=\tilde y_{w,0}\approx0.3811$.}
  \label{fig:eigen_compare}
\end{figure}

Figure~\ref{fig:eigen_compare} shows that, as $W$ increases, the numerical eigenfunctions (coloured) converge to the leading-order outer solution $\mathcal{V}_0$ (black).
Since $\mathcal{V}_0=\left(U-c_0\right)/\left(1-c_0\right)$, the black curve vanishes where $U=c_0$, at $y=\sqrt{1-c_0}\approx0.9136$. This is the position of the classical critical layer of the Newtonian TS wave, but here $v$ is regular. The departures from $\mathcal{V}_0$ are confined to the two EICLs and are enlarged in the insets against the inner coordinate $\tilde y$.
At EICL~II (left inset), the eigenfunction develops a localised spike, which is purely an inner-layer feature, and its height decreases with $W$ towards a finite constant (dashed line). This finite-amplitude spike follows from the matching at EICL~II. Since $C_1^{\mathrm{II}-}$ and $C_2^{\mathrm{II}-}$ expand on the same sequences as \eqref{eq:C1expand} and \eqref{eq:C2expand}, substituting \eqref{eq:IImatch} into \eqref{eq:IIpair} gives
\begin{equation}
\tilde v=C_{1,0}^{\mathrm{II}-}-\frac13C_{2,1}^{\mathrm{II}-}+O\!\left(\varepsilon\log\varepsilon\right),
\label{eq:D0def}
\end{equation}
where $\varepsilon\,C_{2,1}^{\mathrm{II}-}$ contributes at $O(1)$ through the factor $1/(3\varepsilon)$ in \eqref{eq:IImatch:b}, whereas $\mathcal C S$ is only $O(\varepsilon)$, and the superscript $\mathrm{II}-$ can equally be $\mathrm{II}+$ by \eqref{eq:IIcontinuity}. The two coefficients are extracted from $\mathcal{V}_0$~\eqref{eq:V0I} and $\mathcal{V}_1$~\eqref{eq:V1closed} at $y_{\mathrm{II},0}^*$,
\begin{subequations}
\label{eq:group_158}
\begin{equation}
C_{1,0}^{\mathrm{II}-} = c_0 = 0.16539726134,
\label{eq:group_158:a}
\end{equation}
\begin{equation}
C_{2,1}^{\mathrm{II}-}
=-\frac{\kappa_1(1-c_0)^2\left[5-(1-c_0)^2\right]}
{15(2-c_0)} = -0.5990754275,
\label{eq:group_158:b}
\end{equation}
\end{subequations}
so that the spike height tends to
\begin{equation}
C_{1,0}^{\mathrm{II}-}-\frac13C_{2,1}^{\mathrm{II}-}=0.3650890705 .
\label{eq:D0value}
\end{equation}

At EICL~IV (right inset), the outer solution approaches $\left|\mathcal{V}_0(1)\right|\approx0.1982$, but within the layer the eigenfunction decreases with $W$ and vanishes at the wall, $\tilde y=\tilde y_{w,0}=z^*/\left|\lambda_0\right|\approx0.3811$, as required by the boundary conditions. This decrease follows from the matching at EICL~IV. Subtracting \eqref{eq:wallBC:a} from \eqref{eq:IVunexpanded} and using \eqref{eq:Bwall} gives
\begin{equation}
\tilde v=C_2^{\mathrm{IV}-}\left[S(\tilde y)-S(\tilde y_w)-\frac{s(\tilde y_w)}{f_2(\tilde y_w)}\Big(F_2(\tilde y)-F_2(\tilde y_w)\Big)\right],
\label{eq:IVinner}
\end{equation}
which is $O(\varepsilon)$ for $\tilde y=O(1)$, since $C_2^{\mathrm{IV}-}=O(\varepsilon)$ by \eqref{eq:C2expand}.

%
%
\section{Physical interpretation}
\label{sec:physics}

\begin{figure}
\centerline{\includegraphics[width=1\linewidth]{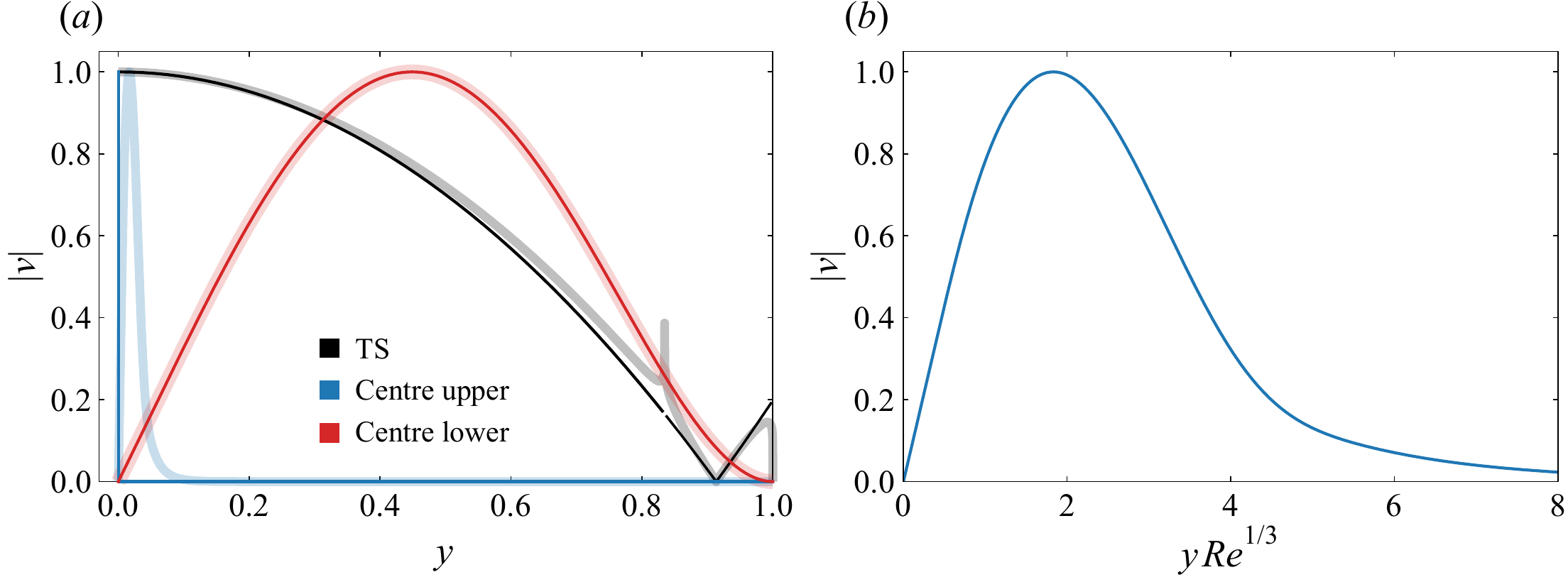}}
  \caption{Eigenfunctions $\left|v\right|$ at $\beta=0.9$, each normalised by its maximum. (a) Half-channel $0\leqslant y\leqslant1$. Thin lines: the limits $W\to\infty$ of the TS wave (black) and the lower (red) and upper (blue) branches of the centre mode of \citet{kerswell_asymptotics_2024}, the latter collapsing onto $y=0$. Thick translucent lines of the same colours: numerical neutral eigenfunctions, at $W=10^{15}$ for the TS wave and $W=10^{3}$ for the centre mode. (b) Close-up of the leading-order centre mode upper branch near $y=0$ in (a), against the rescaled coordinate $y\,Re^{1/3}$.}
  \label{fig:v_compare}
\end{figure}

The viscoelastic TS instability remains a critical-layer instability but now with the number of critical layers doubled from the classical (inertial) `Orr--Sommerfeld' pair to four elasto-inertial critical layers (EICLs). These latter layers are positioned where the phase velocity of the disturbance matches the absolute speed of elastic waves which exist on the base streamlines tensioned by the base polymer stress. These tensioned streamlines support elastic waves travelling along them, relative to the fluid, at the speed
\begin{equation}
c_e(y) := \sqrt{\frac{\left(1-\beta\right)T_{xx}}{Re}} = \left|DU\right|\sqrt{\frac{2\left(1-\beta\right)}{\Gamma}} ,
\label{eq:elasticspeed}
\end{equation}
as identified by \citet{rallison_instability_1995} (see also \cite{page_viscoelastic_2016,page_vorticity_2022}). By \eqref{eq:elasticspeed}, the condition locating the EICLs \eqref{eq:EICLcondition:b} can then be written as
\begin{equation}
c = U \pm c_e ,
\label{eq:resonance}
\end{equation}
where $U \pm c_e$ are the absolute speeds of the elastic waves travelling downstream and upstream including the fluid advection.
Another way of deriving  this resonance condition is to consider the $Re\to\infty$ limit of the equations with $Re/W=\Gamma=O(1)$ so that the solvent viscosity and polymer relaxation are both negligible. This gives the elastic Rayleigh equation \citep{azaiez_linear_1994, rallison_instability_1995}
\begin{align}
& D\left\{ \left[\Gamma \left(U-c\right)^2-2\left(1-\beta\right)(DU)^2 \right]D\left(\frac{v}{U-c}\right)\right\} \nonumber\\
&\hspace{4cm}-k^2\left[\Gamma\left(U-c\right)^2-2\left(1-\beta\right)(DU)^2\right]\frac{v}{U-c}=0,
\end{align}
which is singular {\em only}  where \eqref{eq:resonance} holds.

Elastic waves play no role for the centre mode instability, as the eigenfunctions in Figure~\ref{fig:v_compare} show.
The TS eigenfunction \eqref{eq:V0I} is largest at the centreline filling the channel with two EICLs per half channel, one internal and one at the wall.
On the upper branch of the centre mode, where $Re\propto W^3$, $k\propto Re^{1/3}$ and $1-c\propto Re^{-2/3}$, $v$ vanishes at the centreline and the mode is confined to a centreline layer of thickness $Re^{-1/3}$, which contains the critical point $U=c$ (Figure~\ref{fig:v_compare}(b)).
On the lower branch, in turn, $Re\propto W$ and $k\propto1/Re$, so $kW$ and $kRe$ are $O(1)$ and the eigenfunction is a smooth global profile with no critical layer.

The instabilities also differ in their physical balances in the outer regions. For the TS instability, viscous stresses are unimportant away from the EICLs leaving a balance between inertia and polymer stresses only. For the centre mode instability, 
viscous stresses in the wall-normal direction are always important for both upper and lower  branches (see \S 3.1 and \S 3.2 respectively in \cite{kerswell_asymptotics_2024}).

%
%
\section{Discussion}
\label{sec:conclusions}

We have examined the neutral curve of the TS wave in Oldroyd-B channel flow as $W$ becomes large and derived the asymptotic structure of the neutral eigenfunction in the limit $W \rightarrow \infty$.
Numerically, the neutral curve follows $Re\propto W$ with $c=O(1)$ and $k=O\big(1/\sqrt{\log W}\big)$, where this unconventional scaling of $k$ is required by the matching at the wall.
As $W$ increases, the classical critical layer $U=c$ is first joined and then replaced by two elasto-inertial critical layers (EICLs) in each half of the channel. At large $W$, the eigenfunction therefore consists of two outer regions separated by an interior EICL and bounded by an EICL attached to the wall.

Matched asymptotic expansions in $\varepsilon=1/\log W$ reproduce this structure.
The outer Frobenius solutions (\S\ref{sec:outer}) and the inner solutions (\S\ref{sec:inner}), which satisfy an inhomogeneous Airy equation, are matched at the EICLs (\S\ref{sec:matchII} and \S\ref{sec:matchIV}). Expanding the resulting matching relation gives the solvability conditions, which fix the leading-order properties with terms from higher outer orders (\S\ref{sec:expansion}). Only the outer orders needed to evaluate these conditions are then solved in closed form (\S\ref{sec:solve}), and the conditions select the neutral state (\S\ref{sec:solved}), giving the following scalings as $W\to\infty$,
\refstepcounter{equation}\label{eq:group_163}%
\begin{equation}
c \to 0.1654,
\qquad
k \to \frac{2.34515}{\sqrt{\log W}}
\qquad\text{and}\qquad
\frac{Re}{W} \to 292.44 \left( 1-\beta \right),
\tag{\theequation\textit{a}--\textit{c}}
\end{equation}
where the phase speed $c$ and streamwise wavenumber $k$ are independent of $\beta$.
These results suggest that they may carry over to the ultra-dilute limit $\beta\to1^-$ and $W\to\infty$ with $\Lambda=(1-\beta)W$ fixed, which is relevant to the inertialess centre mode instability \citep{khalid_continuous_2021,kerswell_asymptotics_2024}. Appendix~\ref{app:ultradilute} shows that this is indeed the case.

Physically, the EICLs are thin layers around the singular points of the elastic Rayleigh equation \citep{azaiez_linear_1994,rallison_instability_1995}, where the disturbance travels with elastic waves on the base streamlines tensioned by the polymer stress \citep{rallison_instability_1995,page_viscoelastic_2016,page_vorticity_2022}.
Away from the critical layers, the TS wave is a balance between only inertia and polymer stress  with solvent viscosity confined only to the EICLs, whereas solvent viscosity enters the centre mode instability on both branches, even though its lower branch shares the scaling $Re\propto W$.

%
%
Looking ahead, the region where the TS neutral curve first intersects the centre-mode neutral curve, $W=O(10)$--$O(100)$ and $Re=O(10^3)$--$O(10^4)$ in Figure~\ref{fig:neutral_curves}, is exactly where EIT is found. So far, the evidence suggests that the TS instability is the more likely generating cause \citep{shekar_tollmien-schlichting_2021} as opposed to the centre mode instability \citep{beneitez_multistability_2024}. Given this, studying the finite-amplitude waves which emerge from the TS neutral curve and the solutions which bifurcate off them  is the next logical step. We hope to report on this in the very near future.


\begin{bmhead}[Declaration of interests.]
The authors report no conflict of interest.
\end{bmhead}

\begin{bmhead}[Statement of AI use.]
Claude (Anthropic) was used to help reformulate the authors' inverse-iteration code as a Newton iteration for the neutral point, first in $Re$ and $c$ and, at larger $W$, in $\log q$ and $c$, with quadruple-precision arithmetic and grid updating, to help examine the scaling of the wavenumber. Claude also produced the results of Appendix~\ref{app:ultradilute}, which were checked independently with ChatGPT (OpenAI).
\end{bmhead}


\appendix

\section{The scaling of the wavenumber}
\label{app:kscaling}

This appendix shows that the matching relation \eqref{eq:C1C2exact} requires $k^2=O(\varepsilon)$.
Writing \eqref{eq:outerreduced} in the form \eqref{eq:outerderivative} with its right-hand side $k^2M_2v_{\mathrm{outer}}$ retained, and integrating twice from the centreline, with $v_{\mathrm{outer}}(0)=1$ and $Dv_{\mathrm{outer}}(0)=0$, gives
\begin{equation}
v_{\mathrm{outer}}=\frac{U-c}{1-c}
+k^2\left(U-c\right)\int_0^y\frac{1}{M_2\left(U-c\right)}\int_0^{y_1}M_2\,v_{\mathrm{outer}}\,dy_2\,dy_1,
\label{eq:outerintegral}
\end{equation}
where
\begin{equation}
M_2\left(U-c\right)=-\frac{\Gamma}{1-\beta}\left(y+y_{\mathrm{IV}}^*\right)\left(y-y_{\mathrm{IV}}^*\right)\left(y+y_{\mathrm{II}}^*\right)\left(y-y_{\mathrm{II}}^*\right)
\label{eq:M2Ufactor}
\end{equation}
is a quartic whose only zeros in $0\leqslant y\leqslant1$ are the two EICLs. The integral is continued across EICL~II as in \S\ref{sec:matchII}, whose matching holds for any bounded $k$ with $kW\to\infty$. Near the wall, the simple zero at $y_{\mathrm{IV}}^*$ turns the outer integral into a logarithm, so that
\refstepcounter{equation}\label{eq:C12int}\sublabel{a}{eq:C12int:a}\sublabel{b}{eq:C12int:b}%
\begin{equation}
C_1^{\mathrm{IV}-}=\frac{1-{y_{\mathrm{IV}}^*}^2-c}{1-c}+O\!\left(k^2\right),
\qquad
C_2^{\mathrm{IV}-}=\frac{k^2}{\left.DM_2\right|_{y=y_{\mathrm{IV}}^*}}\int_0^{y_{\mathrm{IV}}^*}M_2\,v_{\mathrm{outer}}\,dy.
\tag{\theequation\textit{a}--\textit{b}}
\end{equation}

Thus $C_1^{\mathrm{IV}-}=O(1)$ and $C_2^{\mathrm{IV}-}=O(k^2)$. Figure~\ref{fig:compare_num_asy}(c) shows that $k$ keeps decreasing up to $W=10^{45}$, so that either $k=O(1)$ or $k\to0$. For $kW\to\infty$, the natural thickness of the layer is $(kW)^{-1/3}$, so \eqref{eq:C1C2exact} can be written on this scale in both cases,
\refstepcounter{equation}\label{eq:C1C2kW}\sublabel{a}{eq:C1C2kW:a}\sublabel{b}{eq:C1C2kW:b}%
\begin{equation}
C_1^{\mathrm{IV}-}=C_2^{\mathrm{IV}-}\left[\frac{sF_2}{f_2}-S+\frac{1}{3}\log\left(kW\right)\right]_{y=1},
\qquad
\frac{1}{3}\log\left(kW\right)=\frac{1}{3\varepsilon}+\frac{1}{3}\log k,
\tag{\theequation\textit{a}--\textit{b}}
\end{equation}
where $s$, $F_2$, $f_2$ and $S$ are now taken in the general inner coordinate $(y-y^*)/(kW)^{-1/3}$, in which they are independent of $k$, and the bracket is dominated by $\log(kW)/3$.
If $k=O(1)$, the bracket in \eqref{eq:C1C2kW:a} grows like $1/(3\varepsilon)$ and $C_2^{\mathrm{IV}-}$ must therefore be $O(\varepsilon)$. With $k^2$ not small, this requires $\int_0^1M_2\,v_{\mathrm{outer}}\,dy=0$ at leading order. A numerical scan shows that this condition has no solution for $0<c<1$ and $0<k<1$, which covers the relevant ranges in Figure~\ref{fig:compare_num_asy}.
If instead $k\to0$, the two sides of \eqref{eq:C1C2kW:a} balance only if $k^2\log(kW)=O(1)$, which gives $k^2=O(\varepsilon)$. This is therefore the only admissible case.


\section{The outer constants at higher orders}
\label{app:outer}

This appendix derives the outer quantities at $O(\varepsilon)$ and $O\!\left(\varepsilon^2\right)$ that are summarised in \S\ref{sec:solve0}.

\subsection{The outer constants at $O(\varepsilon)$}
\label{sec:solve1}

At $O(\varepsilon)$ the normalisation is already used up at leading order, so the centreline conditions become homogeneous,
\begin{equation}
{\mathcal{V}_{1}}(0) = D{\mathcal{V}_{1}}(0) = 0,
\label{eq:centreline}
\end{equation}
and integrating \eqref{eq:Rform:b} twice with \eqref{eq:exactderiv} gives
\begin{equation}
{\mathcal{V}_{1}} = \left( {U - {c_0}} \right)\int_0^y {\frac{1}{{{M_{2,0}} \left( {U - {c_0}} \right)}}\int_0^{{y_1}} {{R_{1}}{\mkern 1mu}\, d{y_2}} {\mkern 1mu}\, d{y_1}}.
\label{eq:Vquadclean}
\end{equation}

Substituting $D\mathcal{V}_0 = DU/\left(1-c_0\right)$ and $D^2\mathcal{V}_0 = D^2U/\left(1-c_0\right)$ into \eqref{eq:R1} gives
\begin{equation}
R_1 = {-\frac{D^2U}{1-c_0}}{M_{2,1}} {-\frac{DU}{1-c_0}}{M_{1,1}}
+ \left(\kappa_1M_{2,0} - M_{0,1}\right)\frac{{U-c_0}}{1-c_0},
\label{eq:R1def}
\end{equation}
where the required blocks are
\begin{subequations}
\label{eq:M1list}
\begin{align}
M_{2,1}&=c_1\left[\frac{16\left(U-c_0\right)}{c_0^3}+\frac{8}{c_0^2}+\frac{{2\left(DU\right)^2}}{\left(U-c_0\right)^2}\right],
\label{eq:M21}\\
M_{1,1}&=c_1\left[\frac{{4\,DU\,D^2U}}{\left(U-c_0\right)^2}-\frac{{8\left(DU\right)^3}}{\left(U-c_0\right)^3}\right],
\label{eq:M11}\\
M_{0,1}&=-\frac{16c_1D^2U}{c_0^3}
+c_1D\left[\frac{{4\,DU\,D^2U}}{\left(U-c_0\right)^2}-\frac{{8\left(DU\right)^3}}{\left(U-c_0\right)^3}\right]
-D^2\left[\frac{{2c_1\left(DU\right)^2}}{\left(U-c_0\right)^2}\right],
\label{eq:M01}\\
M_{2,0}&=-\frac{8\left(U-c_0\right)}{c_0^2}+\frac{{2\left(DU\right)^2}}{U-c_0}.
\label{eq:M20}
\end{align}
\end{subequations}

Performing the quadrature then gives $\mathcal{V}_1$ in closed form,
\begin{equation}
\begin{aligned}
\mathcal{V}_1(y)
={}&-\frac{c_1y^2}{(1-c_0)^2}
\\
&+\frac{\kappa_1(1-y^2-c_0)}{1-c_0}
\Bigg[
\frac{y^2}{10}
+\frac{5(1-c_0)^2-1}
{15c_0(2-c_0)}
\log(1-y^2)
\\
&\hspace{20mm}
-\frac{(1-c_0)^2\left[5-(1-c_0)^2\right]}
{15c_0(2-c_0)}
\left(
\log\!\left(
\frac{y^2}{(1-c_0)^2}-1
\right)-i\pi
\right)
\Bigg],
\end{aligned}
\label{eq:V1closed}
\end{equation}
where the $-i\pi$ arises from continuing the logarithm across EICL~II. This expression is kept in full because it enters $C_{2,2}^{\mathrm{IV}-}$ in \S\ref{sec:solve2}. Expanding \eqref{eq:V1closed} about $y_{\mathrm{IV},0}^*=1$ gives the two Frobenius coefficients at this order,
\begin{equation}
\begin{aligned}
C_{1,1}^{\mathrm{IV}-}
={}&-\frac{c_1}{(1-c_0)^2}
-\frac{\kappa_1c_0}{1-c_0}
\Bigg[
\frac{1}{10}
+\frac{5(1-c_0)^2-1}
{15c_0(2-c_0)}\log 2
\\
&-\frac{(1-c_0)^2\left[5-(1-c_0)^2\right]}
{15c_0(2-c_0)}
\log\!\left(
\frac{c_0(2-c_0)}{(1-c_0)^2}
\right)
+\frac{i\pi}{15}
\left[1+(1-c_0)^2\right]
\Bigg],
\end{aligned}
\label{eq:C11}
\end{equation}
\begin{equation}
C_{2,1}^{\mathrm{IV}-} =  - \frac{{{\kappa _1}\left[ {5{{(1 - {c_0})}^2} - 1} \right]}}{{15(1 - {c_0})(2 - {c_0})}} .
\label{eq:C21}
\end{equation}

\subsection{The outer constants at $O\!\left(\varepsilon^2\right)$}
\label{sec:solve2}

The solvability conditions require only $C_{2,2}^{\mathrm{IV}-}$ at $O\!\left(\varepsilon^2\right)$, and it follows from \eqref{eq:C12int:b} without solving the outer equation at this order. Substituting the expansions \eqref{eq:ladders} into \eqref{eq:C12int:b}, which holds for any $k$, and collecting the $O\!\left(\varepsilon^2\right)$ terms gives
\begin{equation}
C_{2,2}^{\mathrm{IV}-}
=\left(\frac{\kappa_2}{\kappa_1}-\frac{\left.DM_{2,1}\right|_{y=1}}{\left.DM_{2,0}\right|_{y=1}}\right)C_{2,1}^{\mathrm{IV}-}
+\frac{\kappa_1}{\left.DM_{2,0}\right|_{y=1}}
\int_0^1\left(M_{2,1}\mathcal{V}_0+M_{2,0}\mathcal{V}_1\right)dy,
\label{eq:C22general}
\end{equation}
where $C_{2,1}^{\mathrm{IV}-}=\kappa_1\int_0^1M_{2,0}\mathcal{V}_0\,dy/\left.DM_{2,0}\right|_{y=1}$ has been obtained explicitly in~\eqref{eq:C21}. With $\left.DM_{2,0}\right|_{y=1}=16(2-c_0)/c_0^2$ and $\left.DM_{2,1}\right|_{y=1}=-16c_1(4-c_0)/c_0^3$, \eqref{eq:C22general} becomes
\begin{equation}
C_{2,2}^{\mathrm{IV}-}
=
-\left[\kappa_2+\frac{\kappa_1c_1(4-c_0)}{c_0(2-c_0)}\right]
\frac{5(1-c_0)^2-1}{15(1-c_0)(2-c_0)}
+\frac{\kappa_1c_0^2}{16(2-c_0)}
\left(\mathcal{I}_{R}+i\,\mathcal{I}_{I}\right),
\label{eq:C22}
\end{equation}
with
\begin{equation}
\mathcal{I}_{R}+i\,\mathcal{I}_{I}
=\int_0^1\left(M_{2,1}\mathcal{V}_0+M_{2,0}\mathcal{V}_1\right)dy,
\label{eq:IRIIdef}
\end{equation}
where $\mathcal{I}_{R}$ is not needed by the solvability conditions in \S\ref{sec:solved}, since only the imaginary part of $C_{2,2}^{\mathrm{IV}-}$ enters. Taking the imaginary part of \eqref{eq:IRIIdef}, to which only EICL~II contributes, gives
\begin{equation}
\begin{aligned}
\mathcal{I}_{I}
&=\operatorname{Im}\int_0^1\left(M_{2,1}\mathcal{V}_0+M_{2,0}\mathcal{V}_1\right)dy
\\
&=
\frac{
16\pi\kappa_1(1-c_0)
\left[5-(1-c_0)^2\right]
\left[(1-c_0)^2+3(1-c_0)+1\right]
}{
225(2-c_0)
}.
\end{aligned}
\label{eq:II}
\end{equation}


\section{The ultra-dilute limit with $(1-\beta)W$ fixed}
\label{app:ultradilute}

\begin{figure}
\centerline{\includegraphics[width=\linewidth]{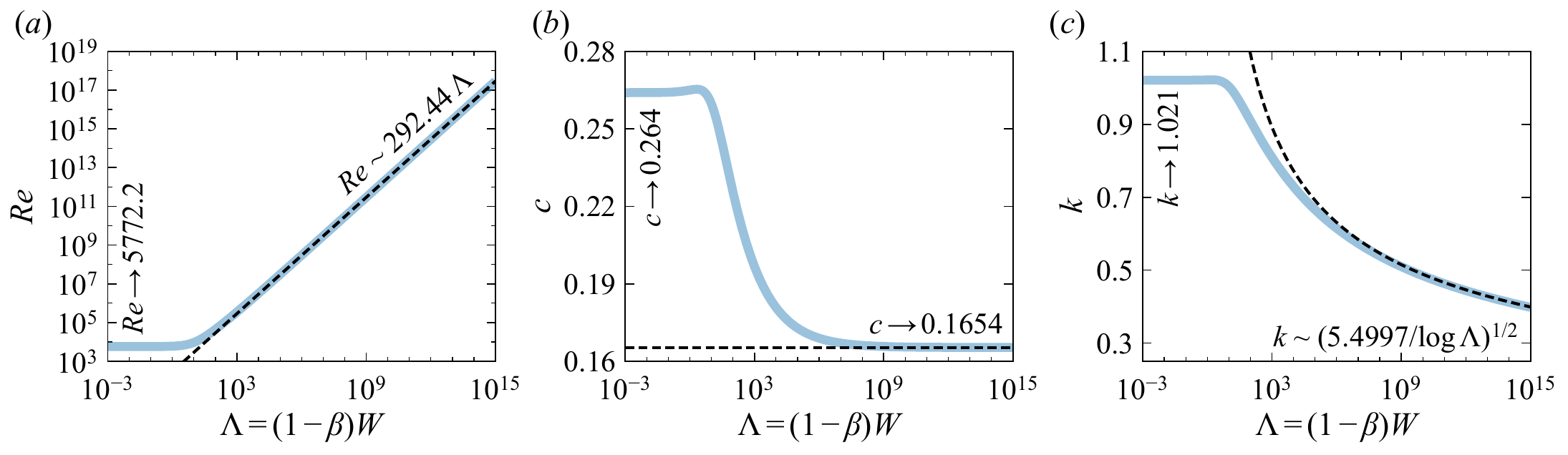}}
\caption{Neutral curve of the TS instability in the limit $\beta\to1$ with $\Lambda=(1-\beta)W$ fixed: (a) $Re$, (b) $c$ and (c) $k$ against $\Lambda$. As $\Lambda\to0$ the Newtonian critical values are recovered, and as $\Lambda\to\infty$ the curve approaches the asymptotic limits \eqref{eq:ultradilute}, shown by the black dashed lines.}
\label{fig:ultradilute}
\end{figure}

The neutral curve and its asymptotic limits in this appendix were computed with Claude (Anthropic) and checked independently with ChatGPT (OpenAI). The inertialess centre mode exists in the limit $\beta\to1$ and $W\to\infty$ with
\begin{equation}
\Lambda:=\left(1-\beta\right)W
\label{eq:Lambdadef}
\end{equation}
held fixed \citep{khalid_continuous_2021,kerswell_asymptotics_2024}. We follow the TS neutral curve in the same limit, in which polymer relaxation vanishes and the polymer stress enters only through the base stress $\left(1-\beta\right)T_{xx}=2\Lambda\left(DU\right)^2$. The neutral curve then depends on $\Lambda$ alone, and is shown in Figure~\ref{fig:ultradilute}.

As $\Lambda\to0$ the Newtonian critical values $Re=5772.2$, $k=1.021$ and $c=0.264$ are recovered \citep{drazin_hydrodynamic_2004}. It leaves them near $\Lambda\approx10$ and changes smoothly up to $\Lambda\approx10^{5}$. As $\Lambda\to\infty$ it approaches
\refstepcounter{equation}\label{eq:ultradilute}\sublabel{a}{eq:ultradilute:a}\sublabel{b}{eq:ultradilute:b}\sublabel{c}{eq:ultradilute:c}%
\begin{equation}
\frac{Re}{\Lambda}\to292.44,
\qquad
c\to0.1654
\qquad\text{and}\qquad
k\to\frac{2.34515}{\sqrt{\log\Lambda}},
\tag{\theequation\textit{a}--\textit{c}}
\end{equation}
which are the large-$W$ results \eqref{eq:group_163} with $(1-\beta)W$ replaced by $\Lambda$. In the ultra-dilute limit, the scalings \eqref{eq:balance} therefore hold as $\Lambda\to\infty$, and with the same leading-order values $c_0$ and $\kappa_1$.

\phantomsection
\addcontentsline{toc}{section}{References}
\bibliographystyle{jfm}
\bibliography{references}

\end{document}